\documentclass[preprint,3p,times,authoryear]{elsarticle}
\usepackage{amsmath}
\usepackage{graphicx}
\usepackage{pdfpages}
\usepackage{booktabs}
\usepackage{longtable}
\usepackage{array}
\usepackage{caption}
\usepackage{xcolor}
\usepackage{xurl}

\usepackage[hidelinks]{hyperref}
\newcommand{\doi}[1]{\href{https://doi.org/#1}{\nolinkurl{#1}}}
\input{supplementary_labels.tex}

\newcommand{\numIspsTotal}{729{,}216}

\newcommand{\numDkNoDirectionSharePre}{0.4\%}

\newcommand{\numDkSpreadPre}{108.23}

\newcommand{\numDkNoDirectionSharePost}{15.0\%}

\newcommand{\numDkSpreadPost}{74.72}

\newcommand{\numNoSpreadPre}{15.41}

\newcommand{\numNoSpreadPost}{11.86}

\newcommand{\numDkSpreadChange}{\ensuremath{-}33.50}

\newcommand{\numDkSpreadChangeMechanical}{\ensuremath{-}15.81}

\newcommand{\numDkRulePartSmallest}{\ensuremath{-}0.01}

\newcommand{\numDkRulePartLargest}{\ensuremath{-}66.03}

\newcommand{\numPretrendVsNoWeekMinusFour}{25.72}

\newcommand{\numPretrendVsNoWeekMinusThree}{40.56}

\newcommand{\numPretrendVsNoWeekMinusThreeLow}{7.90}

\newcommand{\numPretrendVsNoWeekMinusThreeHigh}{71.81}

\newcommand{\numPretrendVsNoWeekMinusTwo}{28.69}

\newcommand{\numMfrrShareWindowMinZone}{48.4\%}

\newcommand{\numAEightFiveComparedTotal}{726{,}593}

\newcommand{\numAEightFiveDiffersTotal}{5}

\newcommand{\numEOneRoundTwoSpread}{\ensuremath{-}29.89}

\newcommand{\numEOneRoundTwoSpreadLow}{\ensuremath{-}48.88}

\newcommand{\numEOneRoundTwoSpreadHigh}{\ensuremath{-}11.07}

\newcommand{\numBorderBalancingRequests}{120}

\newcommand{\numBorderBalancingRequestsWithData}{0}

\newcommand{\numControlBalancingRequests}{18}

\newcommand{\numControlBalancingRequestsWithData}{6}

\newcommand{\numDkReqRulePart}{\ensuremath{-}16.66}

\newcommand{\numDkReqRulePartLow}{\ensuremath{-}20.64}

\newcommand{\numDkReqRulePartHigh}{\ensuremath{-}13.25}

\newcommand{\numDkReqRemovedShare}{14.5\%}

\newcommand{\numDkReqRemovedShareLow}{12.9\%}

\newcommand{\numDkReqRemovedShareHigh}{16.5\%}

\newcommand{\numDkReqRemovedMean}{114.86}

\newcommand{\numDkReqRemovedMeanLow}{93.64}

\newcommand{\numDkReqRemovedMeanHigh}{141.89}

\newcommand{\numDkReqKeptMeanPre}{107.62}

\newcommand{\numDkReqDirectedPart}{\ensuremath{-}16.84}

\newcommand{\numDkReqDirectedPartLow}{\ensuremath{-}34.07}

\newcommand{\numDkReqDirectedPartHigh}{0.64}

\newcommand{\numDkReqKeptChange}{\ensuremath{-}19.75}

\newcommand{\numDkReqKeptChangeLow}{\ensuremath{-}39.74}

\newcommand{\numDkReqKeptChangeHigh}{0.66}

\newcommand{\numDkReqKeptVsNo}{\ensuremath{-}16.21}

\newcommand{\numDkReqKeptVsNoLow}{\ensuremath{-}37.80}

\newcommand{\numDkReqKeptVsNoHigh}{4.92}

\newcommand{\numDidMedianVsNo}{\ensuremath{-}14.38}

\newcommand{\numDidMedianVsNoLow}{\ensuremath{-}21.99}

\newcommand{\numDidMedianVsNoHigh}{\ensuremath{-}6.51}

\newcommand{\numFiReqRulePart}{0.03}

\newcommand{\numFiReqRulePartLow}{\ensuremath{-}0.02}

\newcommand{\numFiReqRulePartHigh}{0.11}

\newcommand{\numFiReqChange}{\ensuremath{-}9.92}

\newcommand{\numFiReqChangeLow}{\ensuremath{-}42.00}

\newcommand{\numFiReqChangeHigh}{14.91}

\newcommand{\numFiReqNoDirectionSharePre}{0.6\%}

\newcommand{\numFiReqNoDirectionSharePost}{0.2\%}

\newcommand{\numFiReqSmallSharePost}{15.4\%}

\newcommand{\numFiReqSmallSharePostLow}{13.3\%}

\newcommand{\numFiReqSmallSharePostHigh}{17.4\%}

\newcommand{\numFiReqSmallDirectedSharePost}{99.6\%}

\newcommand{\numFiReqSmallDirectedSharePostLow}{99.2\%}

\newcommand{\numFiReqSmallDirectedSharePostHigh}{99.9\%}

\newcommand{\numFiDirSmallIsps}{1{,}155}

\newcommand{\numFiDirSmallMfrrAgreement}{86.2\%}

\newcommand{\numFiDirSmallMfrrAgreementLow}{81.7\%}

\newcommand{\numFiDirSmallMfrrAgreementHigh}{89.9\%}

\newcommand{\numFiDirLargeMfrrAgreement}{89.1\%}

\newcommand{\numFiDirLargeMfrrAgreementLow}{86.6\%}

\newcommand{\numFiDirLargeMfrrAgreementHigh}{91.2\%}

\newcommand{\numFiDirSmallExportNonzero}{90.3\%}

\newcommand{\numFiDirSmallExportAgreement}{77.1\%}

\newcommand{\numFiDirSmallExportAgreementLow}{72.2\%}

\newcommand{\numFiDirSmallExportAgreementHigh}{81.4\%}

\newcommand{\numFiDirSmallNeedAgreement}{55.0\%}

\newcommand{\numFiDirSmallNeedAgreementLow}{50.7\%}

\newcommand{\numFiDirSmallNeedAgreementHigh}{59.1\%}

\newcommand{\numFiDirSmallNeedExportAgreement}{84.9\%}

\newcommand{\numFiDirSmallNeedExportAgreementLow}{80.1\%}

\newcommand{\numFiDirSmallNeedExportAgreementHigh}{88.9\%}

\newcommand{\numFiDirSmallAfrrAgreement}{58.6\%}

\newcommand{\numFiDirSmallAfrrAgreementLow}{54.6\%}

\newcommand{\numFiDirSmallAfrrAgreementHigh}{62.6\%}

\newcommand{\numFiDirLargeNeedAgreement}{75.6\%}

\newcommand{\numFiDirLargeNeedAgreementLow}{71.8\%}

\newcommand{\numFiDirLargeNeedAgreementHigh}{79.0\%}

\newcommand{\numDkReqKeptNeedKs}{0.03}

\newcommand{\numDkReqKeptNeedMedianPre}{119}

\newcommand{\numDkReqKeptNeedMedianPost}{114}

\newcommand{\numDkPlaceboDates}{14}

\newcommand{\numDkPlaceboKeptVsNoMin}{\ensuremath{-}37.50}

\newcommand{\numDkPlaceboKeptVsNoMax}{19.83}

\newcommand{\numDkPlaceboKeptVsNoExcludingZero}{4}

\newcommand{\numDkPlaceboKeptVsNoAtLeastMain}{5}

\newcommand{\numDkWindowRulePartMin}{\ensuremath{-}16.85}

\newcommand{\numDkWindowRulePartMax}{\ensuremath{-}13.74}

\newcommand{\numDkMappingAfterZeroNoDirectionMin}{98.3\%}

\newcommand{\numDkMappingAfterLargeNoDirectionMax}{0.8\%}

\newcommand{\numDkReqRulePartParallel}{\ensuremath{-}13.80}

\newcommand{\numDkReqRulePartParallelLow}{\ensuremath{-}18.21}

\newcommand{\numDkReqRulePartParallelHigh}{\ensuremath{-}9.46}

\newcommand{\numDkReqQStar}{14.5\%}

\newcommand{\numFiReqQStar}{\ensuremath{-}0.1\%}

\newcommand{\numDkOneReqRulePart}{\ensuremath{-}7.97}

\newcommand{\numDkOneReqRulePartLow}{\ensuremath{-}11.54}

\newcommand{\numDkOneReqRulePartHigh}{\ensuremath{-}5.11}

\newcommand{\numDkOneReqChange}{\ensuremath{-}17.14}

\newcommand{\numDkTwoReqRulePart}{\ensuremath{-}25.36}

\newcommand{\numDkTwoReqRulePartLow}{\ensuremath{-}33.12}

\newcommand{\numDkTwoReqRulePartHigh}{\ensuremath{-}18.76}

\newcommand{\numDkTwoReqChange}{\ensuremath{-}49.86}

\newcommand{\numFiBandTenRulePart}{0.03}

\newcommand{\numFiBandTwentyfiveRulePart}{0.03}

\newcommand{\numDkPseudoDates}{14}

\newcommand{\numDkPseudoRulePartMin}{\ensuremath{-}0.05}

\newcommand{\numDkPseudoRulePartMax}{0.06}

\newcommand{\numDkPseudoRulePartExcludingZero}{3}

\newcommand{\numDkPseudoPreRulePart}{\ensuremath{-}0.15}

\newcommand{\numDkPseudoPreRulePartLow}{\ensuremath{-}0.42}

\newcommand{\numDkPseudoPreRulePartHigh}{0.21}

\newcommand{\numDkReqChangeLow}{\ensuremath{-}52.21}

\newcommand{\numDkReqChangeHigh}{\ensuremath{-}15.19}

\newcommand{\numFiReqRulePartShare}{0.16}

\newcommand{\numFiReqRulePartShareLow}{0.03}

\newcommand{\numFiReqRulePartShareHigh}{0.33}

\newcommand{\numFiReqRSharePre}{19.0\%}

\newcommand{\numPanelDkBandDelta}{\ensuremath{-}33.50}

\newcommand{\numPanelDkBandDeltaLow}{\ensuremath{-}52.64}

\newcommand{\numPanelDkBandDeltaHigh}{\ensuremath{-}15.52}

\newcommand{\numPanelDkBandSZero}{0.4\%}

\newcommand{\numPanelDkBandSOne}{15.0\%}

\newcommand{\numPanelDkBandBoundLow}{\ensuremath{-}65.95}

\newcommand{\numPanelDkBandBoundHigh}{\ensuremath{-}0.13}

\newcommand{\numPanelDkDemandDelta}{5.75}

\newcommand{\numPanelDkDemandDeltaLow}{\ensuremath{-}3.59}

\newcommand{\numPanelDkDemandDeltaHigh}{14.50}

\newcommand{\numPanelDkDemandSZero}{15.9\%}

\newcommand{\numPanelDkDemandSOne}{18.1\%}

\newcommand{\numPanelDkDemandBoundLow}{\ensuremath{-}12.37}

\newcommand{\numPanelDkDemandBoundHigh}{0.00}

\newcommand{\numPanelNoBandDelta}{\ensuremath{-}4.52}

\newcommand{\numPanelNoBandDeltaLow}{\ensuremath{-}6.17}

\newcommand{\numPanelNoBandDeltaHigh}{\ensuremath{-}2.89}

\newcommand{\numPanelNoBandSZero}{0.1\%}

\newcommand{\numPanelNoBandSOne}{1.4\%}

\newcommand{\numPanelNoBandBoundLow}{\ensuremath{-}1.54}

\newcommand{\numPanelNoBandBoundHigh}{0.00}

\newcommand{\numPanelSeDirectDelta}{\ensuremath{-}3.53}

\newcommand{\numPanelSeDirectDeltaLow}{\ensuremath{-}18.44}

\newcommand{\numPanelSeDirectDeltaHigh}{9.45}

\newcommand{\numPanelSeDirectSZero}{0.2\%}

\newcommand{\numPanelSeDirectSOne}{0.1\%}

\newcommand{\numPanelSeScheduledDelta}{\ensuremath{-}2.28}

\newcommand{\numPanelSeScheduledDeltaLow}{\ensuremath{-}8.65}

\newcommand{\numPanelSeScheduledDeltaHigh}{4.64}

\newcommand{\numPanelSeScheduledSZero}{0.1\%}

\newcommand{\numPanelSeScheduledSOne}{0.1\%}

\newcommand{\numPanelSeScheduledBoundLow}{\ensuremath{-}0.47}

\newcommand{\numPanelSeScheduledBoundHigh}{0.00}

\newcommand{\numPanelFiBandDelta}{\ensuremath{-}9.92}

\newcommand{\numPanelFiBandDeltaLow}{\ensuremath{-}42.13}

\newcommand{\numPanelFiBandDeltaHigh}{14.88}

\newcommand{\numPanelFiBandSZero}{0.6\%}

\newcommand{\numPanelFiBandSOne}{0.2\%}

\newcommand{\numPanelFiBandOffDelta}{\ensuremath{-}9.38}

\newcommand{\numPanelFiBandOffDeltaLow}{\ensuremath{-}24.39}

\newcommand{\numPanelFiBandOffDeltaHigh}{6.30}

\newcommand{\numPanelFiBandOffSZero}{0.1\%}

\newcommand{\numPanelFiBandOffSOne}{0.2\%}

\newcommand{\numPanelFiBandOffBoundLow}{\ensuremath{-}0.96}

\newcommand{\numPanelFiBandOffBoundHigh}{0.00}

\newcommand{\numPanelNoElasticDelta}{1.89}

\newcommand{\numPanelNoElasticDeltaLow}{\ensuremath{-}0.42}

\newcommand{\numPanelNoElasticDeltaHigh}{4.15}

\newcommand{\numPanelNoElasticSZero}{0.2\%}

\newcommand{\numPanelNoElasticSOne}{0.1\%}

\newcommand{\numPanelDkModelDelta}{1.34}

\newcommand{\numPanelDkModelDeltaLow}{\ensuremath{-}28.07}

\newcommand{\numPanelDkModelDeltaHigh}{28.35}

\newcommand{\numPanelDkModelSZero}{4.8\%}

\newcommand{\numPanelDkModelSOne}{0.6\%}

\newcommand{\numPanelFiWeightedDelta}{\ensuremath{-}20.91}

\newcommand{\numPanelFiWeightedDeltaLow}{\ensuremath{-}28.65}

\newcommand{\numPanelFiWeightedDeltaHigh}{\ensuremath{-}13.65}

\newcommand{\numPanelFiWeightedSZero}{0.1\%}

\newcommand{\numPanelFiWeightedSOne}{0.1\%}

\newcommand{\numPanelSeRepricingDelta}{\ensuremath{-}7.81}

\newcommand{\numPanelSeRepricingDeltaLow}{\ensuremath{-}20.86}

\newcommand{\numPanelSeRepricingDeltaHigh}{4.13}

\newcommand{\numPanelSeRepricingSZero}{0.1\%}

\newcommand{\numPanelSeRepricingSOne}{0.3\%}

\newcommand{\numPanelFiLastBidDelta}{\ensuremath{-}19.33}

\newcommand{\numPanelFiLastBidDeltaLow}{\ensuremath{-}35.89}

\newcommand{\numPanelFiLastBidDeltaHigh}{\ensuremath{-}1.87}

\newcommand{\numPanelFiLastBidSZero}{1.6\%}

\newcommand{\numPanelFiLastBidSOne}{0.6\%}

\newcommand{\numPanelAlgorithmDelta}{5.78}

\newcommand{\numPanelAlgorithmDeltaLow}{1.69}

\newcommand{\numPanelAlgorithmDeltaHigh}{10.05}

\newcommand{\numPanelAlgorithmSZero}{3.3\%}

\newcommand{\numPanelAlgorithmSOne}{3.2\%}

\newcommand{\numPanelCorrectionsDelta}{3.48}

\newcommand{\numPanelCorrectionsDeltaLow}{\ensuremath{-}0.70}

\newcommand{\numPanelCorrectionsDeltaHigh}{8.13}

\newcommand{\numPanelCorrectionsSZero}{3.4\%}

\newcommand{\numPanelCorrectionsSOne}{3.1\%}

\newcommand{\numPanelDkModelFormPostMfrr}{54.16}

\newcommand{\numPanelDkModelFormPostMfrrLow}{49.22}

\newcommand{\numPanelDkModelFormPostMfrrHigh}{59.30}

\newcommand{\numPanelDkModelFormPreDownMin}{23.26}

\newcommand{\numPanelDkModelFormPreDownMfrr}{9.13}

\newcommand{\numPanelDkModelCheckOldPreMfrr}{85.9\%}

\newcommand{\numPanelFiWeightedFormPostDownMin}{\ensuremath{-}7.11}

\newcommand{\numPanelFiWeightedFormPostDownMfrr}{0.19}

\newcommand{\numReformGbMeanPriceBefore}{43.38}

\newcommand{\numReformGbMeanPriceAfter}{41.34}

\newcommand{\numReformGbOldFormulaAfter}{40.99}

\newcommand{\numReformGbNewFormulaAfter}{41.33}

\newcommand{\numPanelCountIdentified}{2}

\newcommand{\numPanelCountNotComputable}{4}

\newcommand{\numPanelCountMapped}{14}

\newcommand{\numFiDirSmallMfrrChance}{50.4\%}

\newcommand{\numFiDirSmallNeedChance}{49.8\%}

\newcommand{\numFiDirSmallNeedExportChance}{50.3\%}

\newcommand{\numFiDirSmallExportChance}{50.1\%}

\newcommand{\numFiDirSmallAfrrChance}{49.8\%}

\newcommand{\numFiDirLargeMfrrChance}{50.7\%}

\newcommand{\numFiDirLargeNeedChance}{52.2\%}

\newcommand{\numMechToneADiff}{0.5}

\newcommand{\numMechTtwoFiActual}{0.03}

\newcommand{\numMechTtwoFiCounterfactual}{\ensuremath{-}7.20}

\newcommand{\numMechTtwoFiCounterfactualLow}{\ensuremath{-}9.60}

\newcommand{\numMechTtwoFiCounterfactualHigh}{\ensuremath{-}5.08}

\newcommand{\numMechTtwoDkActual}{\ensuremath{-}16.66}

\newcommand{\numMechTtwoDkActualLow}{\ensuremath{-}21.04}

\newcommand{\numMechTtwoDkActualHigh}{\ensuremath{-}13.31}

\newcommand{\numMechTtwoDkCounterfactual}{\ensuremath{-}4.47}

\newcommand{\numMechTtwoDkCounterfactualLow}{\ensuremath{-}5.67}

\newcommand{\numMechTtwoDkCounterfactualHigh}{\ensuremath{-}3.49}

\newcommand{\numMechTthreeRepricingTotal}{\ensuremath{-}0.06}

\newcommand{\numMechTthreeRepricingTotalLow}{\ensuremath{-}0.14}

\newcommand{\numMechTthreeRepricingTotalHigh}{0.01}

\newcommand{\numMechTthreePartRemoved}{\ensuremath{-}0.05}

\newcommand{\numMechTthreeShareUnchanged}{99.8\%}

\newcommand{\numMechTfourRemovedDiffLow}{\ensuremath{-}0.62}

\newcommand{\numMechTfourRemovedDiffHigh}{83.98}

\newcommand{\numMechTfourRemovedMeanShared}{135.80}

\newcommand{\numMechTfourRemovedMeanNotShared}{100.21}

\newcommand{\numDkReqRulePartPerTenthR}{\ensuremath{-}1.67}

\newcommand{\numDkReqRQuarterChange}{0.50}

\makeatletter
\def\ps@pprintTitle{\let\@oddhead\@empty\let\@evenhead\@empty
  \def\@oddfoot{\hfill\thepage\hfill}\let\@evenfoot\@oddfoot}
\makeatother

\begin{document}

\begin{frontmatter}

\title{How deadbands reprice imbalance prices in Nordic balancing markets}

\author[1]{My Thi Diem Phan}
\address[1]{Working paper, December 2026}

\begin{abstract}
Regulators often judge balancing market reforms by the prices that follow, yet some reforms change how the price is computed. A deadband rounds a small need for manual frequency restoration reserves (mFRR) to zero, so the settlement period loses its direction and settles at the day-ahead price. The Danish deadband of June 2025 removed the direction of 14.5\% of imbalance settlement periods, whereas a similar Finnish deadband removed almost none, because 99.6\% of the periods with a small need kept their direction. Energinet set the direction by each zone's own need, while Fingrid uses mFRR activations in the wider area containing Finland. We split the change in the spread between imbalance and day-ahead prices into a repricing effect, the part the new rule alone produces, and a residual change holding the market response and all other changes. In Denmark the mean spread fell by 33.5 EUR/MWh, and under two assumptions on the spreads of the removed periods the repricing effect accounts for 13.8 to 16.7 EUR/MWh of this fall, while in Finland it is 0.03 EUR/MWh. A difference-in-differences estimate attributes 29.9 EUR/MWh to the Danish deadband without separating the two parts, so the market response is undetermined. Across 14 dated Nordic rule changes, public data identify the repricing effect only where Energinet or Fingrid publish the input that names the repriced periods, so regulators should ask system operators to publish this input and state the repricing effect of each new rule.

\end{abstract}


\end{frontmatter}

\section{Introduction}
\label{sec:intro}

Across Europe, system operators are rewriting the rules of balancing markets, from common European platforms to national rules on how imbalances are priced \citep{eu2017ebgl,entsoe2026mari,entsoe2026picasso}. These rules matter because electricity must be produced at the same moment as it is consumed. Market parties therefore sell and buy most of their power a day ahead, and each of them commits to a schedule for every quarter hour, but real deliveries never match these schedules exactly. The system operator closes the gap with balancing energy, and each balance responsible party (BRP) pays or receives the imbalance price for its own deviation. The spread between the imbalance price and the day-ahead price is thus the price of deviating from a schedule, and regulators track it as a measure of how well balancing works \citep{acer2026mmrintegration,compasslexecon2026ishm}. Some balancing rules, however, change how the imbalance price is computed, so they can move this spread even when no market party changes what it does.

In June 2025, the Danish transmission system operator (TSO) Energinet began rounding any net need for manual frequency restoration reserves (mFRR) of 25~MW or less to zero \citep{energinet2025deadband,energinet2025deadbandlive}. Over the next twelve weeks, the share of Danish imbalance settlement periods (ISPs) without a dominating direction rose from \numDkNoDirectionSharePre{} to \numDkNoDirectionSharePost, while the mean spread changed by $\numDkSpreadChange$~EUR/MWh. When Fingrid introduced a floating deadband of a similar kind in Finland in November 2025 \citep{fingrid2025webinarbspbrp,fingrid2026webinarq1}, the share of Finnish ISPs without a direction, by contrast, stayed at \numFiReqNoDirectionSharePre{} before and \numFiReqNoDirectionSharePost{} during the band. Two similar rules, on the same Nordic platform, thus left two different traces in the data.

This difference matters for how regulators judge reforms. Because an ISP without a direction settles at the day-ahead price, its spread is zero by definition \citep[Section~7.1.4]{esett2026nbshandbook}, and a deadband that removes directions lowers the mean spread even if no market party changes a single bid. A before-and-after or difference-in-differences comparison nonetheless credits the whole fall to the reform. To separate the two sources of the fall, we call the part that the new rule produces on the same market state the repricing effect, and the rest the residual change, which holds the market response together with every other change of the period. A regulator who asks whether a rule changed prices needs both parts. A regulator who asks whether bids, activations or the behaviour of BRPs responded needs the residual change, and can read an estimate as that response only after the repricing effect is removed.

Which of the two traces a deadband leaves depends on the rule that defines the dominating direction, and this rule differs between TSOs \citep[p.~8]{nordenergi2025impact}. For a deadband, the repricing effect is the share of ISPs that lose their direction times the spread those ISPs would otherwise have had (Section~\ref{sec:model}), and the direction rule sets the first factor. Energinet set the direction of each Danish zone by the zone's own mFRR request, so a band on the request removed the direction of \numDkReqRemovedShare{} of Danish ISPs. Fingrid, in contrast, sets the Finnish direction by mFRR activations in the uncongested area that contains Finland \citep{fingrid2026imbalancepricing}, so an ISP with a small Finnish need keeps the direction of the area. The second factor matters as well, because one might expect the ISPs with the smallest needs to have the smallest spreads, yet in Denmark the removed ISPs had a mean spread of \numDkReqRemovedMean{}~EUR/MWh before the change, against \numDkReqKeptMeanPre{}~EUR/MWh for the kept ISPs. A possible reason is that a zone that shares its mFRR price with its neighbours can face a large price even when its own need is small.

Since Energinet and Fingrid publish the need, both factors can be measured. After the Danish deadband of 2 June 2025, the repricing effect is $\numDkReqRulePart$~EUR/MWh if the removed ISPs would have kept their earlier spreads, and $\numDkReqRulePartParallel$~EUR/MWh if their spreads would have changed like those of the other ISPs. The deadband thus repriced two fifths to one half of the change of $\numDkSpreadChange$~EUR/MWh (Section~\ref{sec:deadbands}), and the rest of the change is not determined, because changes of the same size occur at placebo dates. In Finland the repricing effect is $\numFiReqRulePart$~EUR/MWh, because \numFiReqSmallDirectedSharePost{} of the Finnish ISPs with a small need kept a direction (Section~\ref{sec:traces}). A pre-specified difference-in-differences estimate against Norway, by contrast, credits the Danish deadband with $\numEOneRoundTwoSpread$~EUR/MWh, about twice the repricing effect, and so cannot be read as the market response (Section~\ref{sec:did}).

Evaluating a reform that changes how the price is computed is not a problem of deadbands or of the Nordic countries alone, because system operators and regulators revise balancing price rules often. Great Britain changed its cash-out formula in 2015 \citep{ofgem2015p305}, Germany its balancing energy price in 2020 and 2021 \citep{bnetza2020bk619552,bnetza2021bk620345,bnetza2022bk621192}, and Australia moved to five-minute settlement in 2021 \citep{aemo2022qed}. Where regulators hold the settlement data, they can apply the old rule to the periods after a reform, as Elexon and Ofgem did after the British reform \citep{elexon2017p305pir,ofgem2018ebscr}. Outside evaluators, however, have only published prices. Across the \numPanelCountMapped{} dated Nordic rule changes since the automated balancing market started, the public data we found identify the repricing effect for the \numPanelCountIdentified{} deadbands and, through the satisfied demand that Energinet publishes, for the Danish direction rule of March 2026. They bound it for the other rules that remove directions and allow no computation for \numPanelCountNotComputable{} (Section~\ref{sec:panel}), so whether a reform can be evaluated from outside depends on what the system operators publish.

The repricing effect of the Nordic deadbands may change soon, because Fingrid keeps its area-based direction rule only until the Nordic connection to the European mFRR platform MARI \citep{fingrid2026imbalancepricing,entsoe2026mari}, expected after the summer of 2027 \citep{nbm2026maritimeline}. If the Nordic direction rules change with MARI, the repricing effect of every existing deadband changes with them. For a deadband on a need that the TSO already holds, Eq.~\eqref{eq:deadband} then lets the TSO compute this effect before the new rule takes effect.

To our knowledge, no study of a balancing reform separates the part of an imbalance price change that the new rule computes from the market response, although regulators judge reforms by this price. The paper addresses this gap with three contributions to energy policy.
\begin{itemize}
\item For market design, it shows that two deadbands of a similar kind had different repricing effects, and that the data are consistent with the rule that defines the dominating direction as the source of the difference (Sections~\ref{sec:traces} to~\ref{sec:why}).
\item For the evaluation of reforms, it gives a simple split of a price change into the part that the new rule produces and the rest, and it states when public data identify, bound or cannot compute the first part (Sections~\ref{sec:model} and~\ref{sec:panel}).
\item For market monitoring and transparency, it names the published series that let an outside evaluator make this split, and it shows which of them the Nordic system operators provide (Sections~\ref{sec:panel} and~\ref{sec:conclusion}).
\end{itemize}

These contributions build on three strands of work. Studies of balancing markets compare design and imbalance pricing across countries \citep{vandezande2010well,hirth2015balancing,vanderveen2016electricity} and examine voluntary bids in the new European design \citep{poplavskaya2021making}. Other studies ask how market parties respond to imbalance prices and use intraday trading to balance their positions \citep{vanderveen2012agent,just2015strategic,koch2019shortterm,eicke2021balancing}, and \citet{clo2019effect} evaluate an Italian pricing rule with imbalance volumes, an outcome that the price formula does not compute. Studies of difference-in-differences designs examine pre-trends, serial correlation and the sensitivity of parallel trends to the scale of the outcome \citep{roth2023trending,roth2022pretest,rambachan2023more,bertrand2004much,roth2023parallel}, while the threat here is a treatment that changes the rule that computes the outcome. The split itself has the form of the decompositions of labour and public economics \citep{fortin2011decomposition,saez2012elasticity}. Earlier reviews of published balancing data \citep{hirth2018entsoe,acer2025opiniontransparency,energiforsk2026passive} bear on which rule changes an outside evaluator can check.

Section~\ref{sec:market} describes Nordic balancing and the two deadbands. Section~\ref{sec:data} gives the overview of the study in Figure~\ref{fig:workflow}, the split and the data. Section~\ref{sec:results} reports and discusses the results, and Section~\ref{sec:conclusion} draws the conclusions and policy implications.

\section{Nordic balancing and the two deadbands}\label{sec:market}

The Nordic power system has 12 bidding zones, NO1 to NO5 in Norway, SE1 to SE4 in Sweden, DK1 and DK2 in Denmark, and FI in Finland. From 2020 in Sweden and 2021 in Norway, the day-ahead prices of the northern zones moved away from Continental prices, while NO1, NO2, SE3 and SE4 stayed coupled to them \citep{phan2026divergence}. A BRP pays or receives the imbalance price for the difference between its contracted and its metered energy in each 15-min ISP. The Nordic countries apply a single imbalance price, so a short and a long BRP in the same zone and ISP settle at the same price \citep{nbm2021singleprice,acer2020decision18annexi}. The settlement company eSett, which the four Nordic TSOs own, settles these imbalances and publishes the price of each zone and ISP \citep[Sections~1.5, 2.3.1 and 10.5]{esett2026nbshandbook}.

To restore the balance, the TSOs activate the automatic frequency restoration reserve (aFRR), which follows a control signal within minutes, and the mFRR, which is activated in larger blocks. Since 4 March 2025, an automated energy activation market (EAM) selects mFRR bids for every 15-min ISP \citep{statnett2025eamgolive,fingrid2026webinarq1,nbm2025eampermanent}. Its optimisation gives two connected zones the same mFRR price when no congestion separates them \citep[Section~3.2.2]{nbm2024algorithmmemo}. A zone can therefore face a price that the need of another zone sets.

The imbalance price of a zone and ISP depends on its dominating direction, which is up, down or absent. In Norway and Sweden the price of a directed ISP is the mFRR price of the direction. In Denmark and Finland it is the higher of the mFRR and aFRR up prices in an up ISP and the lower of the two down prices in a down ISP \citep[Section~7.1]{esett2026nbshandbook}, a model that Denmark applies from 19 March 2025 \citep{energinet2026imbalancepricemeta}. An ISP without a direction settles at the day-ahead price in every zone \citep[Section~7.1.4]{esett2026nbshandbook}, so its spread is zero by rule. Supplementary Section~\ref{S-sec:formation} and Supplementary Figure~\ref{S-fig:mfrrshare} show how these rules appear in the data.

The TSOs define the direction in different ways, a difference that Nordenergi has already noted \citep[p.~8]{nordenergi2025impact}. Until 3 March 2026, Energinet set the direction of each Danish zone by its balancing request, the mFRR volume that it requested from the optimisation for that zone \citep{energinet2026imbalancepricemeta}. From 4 March 2026, the satisfied part of the request sets the direction, as Energinet's 2024 design note had proposed \citep[Section~3.2]{energinet2024explanatory}, so both Danish rules use the need of the zone itself. Fingrid, in contrast, sets the Finnish direction only by mFRR activations in the uncongested area that contains Finland, and its worked example gives Finland a down direction while Finland itself has an up activation \citep{fingrid2026imbalancepricing}. Fingrid keeps this rule until the Nordic connection to the European mFRR platform MARI. In both countries, aFRR activations do not set the direction.

A deadband rounds a small mFRR need to zero. From 2 June 2025 at 12:00 local time, Energinet rounds a need of 25~MW or less in either direction to zero, and Energinet expected more ISPs without a direction, priced at the day-ahead price \citep{energinet2025deadband,energinet2025deadbandlive}. In 2024 Energinet had preferred a design without special rules for small imbalances \citep[Section~3.5]{energinet2024explanatory}. Fingrid used a floating deadband on its mFRR request from 6 November 2025 to 23 January 2026, announced at up to 50~MW \citep{fingrid2025webinarbspbrp,fingrid2026webinarq1}. Svenska kraftn\"at introduced tolerance bands for direct and scheduled activations in 2025 \citep{svk2025atgarder}, and Statnett reports a deadband of 10~MW from May 2026 without a day \citep{statnett2026priceelastic,statnett2026prisspikre}.

These deadbands are part of a larger set of rule changes. Table~\ref{tab:timeline} lists every change after the start of the EAM that we could date from an official source. A change is confirmed when the source states both the rule and the date, and partly confirmed when one of the two is missing. Several changes apply to every zone, such as the 15-min day-ahead market from 1 October 2025 \citep{nemo2025dayahead15min}, the updated Nordic mFRR price algorithm of 25 November 2025 and the end of manual price corrections on 8 December 2025 \citep{nbm2025pricespread}. Several of these changes fall inside the windows of Section~\ref{sec:results}, and Sections~\ref{sec:did} and~\ref{sec:checks} name the ones that matter for each comparison. Supplementary Section~\ref{S-sec:s_fichanges} describes the Finnish changes to the aFRR price in 2025.

\begin{table}[tbp]
\centering
\caption{Rule changes that bear on Nordic imbalance prices after the start of the mFRR energy activation market, 4 March 2025 to November 2026. Dates are local time as the sources give them. Status is confirmed when an official source states both the rule and the date, and partly confirmed when one of the two is missing. Sources in Danish, Finnish, Norwegian and Swedish are treated alike.}
\label{tab:timeline}
\scriptsize
\setlength{\tabcolsep}{4pt}
\begin{tabular}{@{}>{\raggedright\arraybackslash}p{0.13\textwidth}>{\raggedright\arraybackslash}p{0.10\textwidth}>{\raggedright\arraybackslash}p{0.31\textwidth}>{\raggedright\arraybackslash}p{0.11\textwidth}>{\raggedright\arraybackslash}p{0.23\textwidth}@{}}
\toprule
Date & Zones & Change & Status & Source \\
\midrule
2025-03-04 & all 12 & mFRR EAM starts & confirmed & \citet{statnett2025eamgolive}, \citet{fingrid2026webinarq1} \\
2025-03-19 & DK1, DK2 & Imbalance price model as in FI & confirmed & \citet{energinet2026imbalancepricemeta} \\
2025-03-26 & FI & FI connects to PICASSO & confirmed & \citet{fingrid2025reservemarketday} \\
2025-04-25 & SE1 to SE4 & Ex-post check and adjustment of mFRR prices beyond $\pm$1000~EUR/MWh (decision of 2025-06-27) & confirmed & \citet{svk2025prisjusteringar} \\
2025-05-06 to 2025-08-25 & FI & Sign error in the avoided-activation value of the FI aFRR price, corrected by eSett & confirmed & \citet{fingrid2025errorpricing} \\
2025-05-07 10:15 & FI & FI and EE border opened for aFRR exchange & confirmed & \citet{fingrid2025picassofiee} \\
2025-06-02 12:00 & DK1, DK2 & $\pm$25~MW deadband on mFRR need & confirmed & \citet{energinet2025deadband} \\
2025-06-18 & SE1 to SE4 & Tolerance band for direct activations, size not stated & confirmed & \citet{svk2025atgarder} \\
2025-09-03 & FI & Last FI bid sets the mFRR price when the Nordic optimisation is bypassed & confirmed & \citet{fingrid2025pricedetermination} \\
2025-10-01 & all 12 & Day-ahead market in 15-min periods (delivery day) & confirmed & \citet{nemo2025dayahead15min} \\
2025-10-07 & SE1 to SE4 & Tolerance band for scheduled activations and damped forecast demand & confirmed & \citet{svk2025atgarder} \\
2025-11-06 to 2026-01-23 & FI & Floating $\pm$50~MW deadband on the mFRR request, no time of day & partly & \citet{fingrid2025webinarbspbrp}, \citet{fingrid2026webinarq1} \\
2025-11-25 & all 12 & Updated Nordic mFRR price algorithm & confirmed & \citet{nbm2025pricespread} \\
2025-12-08 & all 12 & End of manual price corrections for price spreads and of delayed price publication & confirmed & \citet{nbm2025pricespread} \\
2026-01 & all 12 & Prices of four illogical clearings corrected (zones not stated), updated activation optimisation for all zones from 22 January & partly & \citet{statnett2026priskorreksjoner} \\
2026-03-04 & DK1, DK2 & Direction set by the satisfied demand instead of the request & confirmed & \citet{energinet2026imbalancepricemeta} \\
2026-04-16 & NO1 to NO5 & Price-elastic scheduled mFRR demand, last 30~MW (NO4 40~MW) bought only within $\pm$1000~EUR/MWh & confirmed & \citet{statnett2026priceelastic} \\
2026-05 & NO1 to NO5 & Deadband on mFRR demand, 10~MW announced as planned, day not published & partly & \citet{statnett2026priceelastic}, \citet{statnett2026prisspikre} \\
2026-06-01 & FI & Volume-weighted imbalance price of aFRR and mFRR & confirmed & \citet{fingrid2026imbalancepricing} \\
After summer 2027 & all 12 & Connection to MARI, outside the window. The earlier target of Q1 2027 was dropped & planned & \citet{nbm2026maritimeline} \\
\bottomrule
\end{tabular}
\end{table}

\section{Methodology and data}\label{sec:data}

\subsection{Overview}\label{sec:overview}

\begin{figure}[tbp]
\centering
\includegraphics[width=\textwidth]{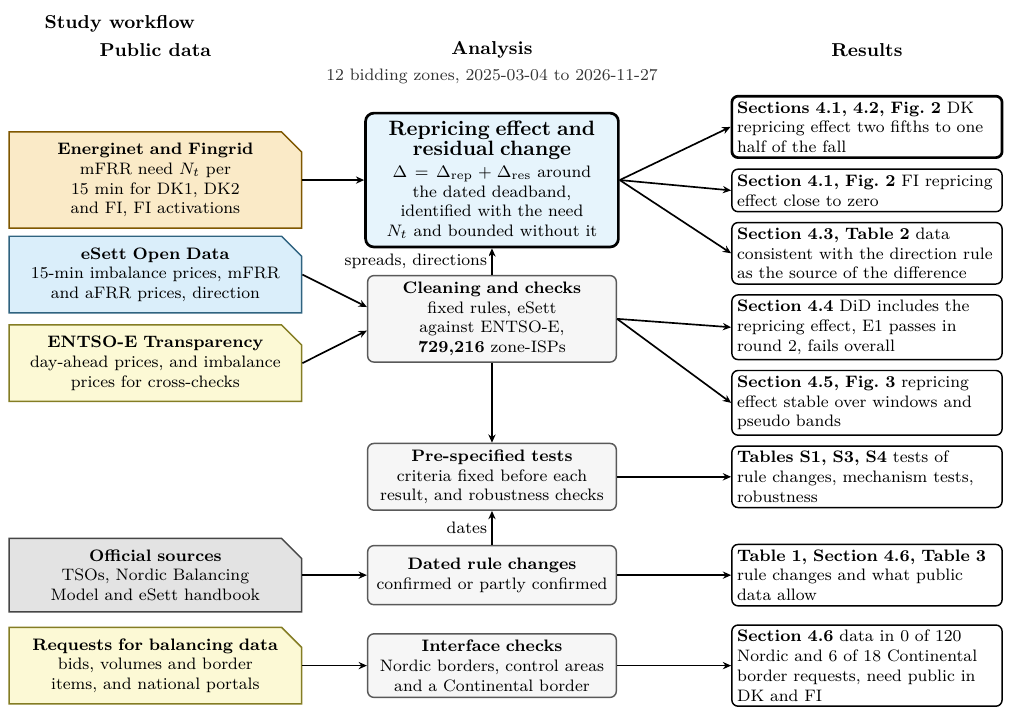}
\caption{Overview of the study. Public data for the 12 Nordic bidding zones, the analysis steps and the result of each step, with the section, table or figure that reports it. The colour of a data box names its source, with sky blue for eSett, yellow for ENTSO-E, orange for Energinet and Fingrid, and grey for official texts.}
\label{fig:workflow}
\end{figure}

Figure~\ref{fig:workflow} follows the study from the public data to the results. Prices and directions from eSett and ENTSO-E pass through fixed cleaning rules and cross-checks. The mFRR need that Energinet and Fingrid publish enters the split of the spread change that Section~\ref{sec:model} defines. Official sources date the rule changes, and requests to the public interfaces show which balancing data an outside evaluator can retrieve. Each result box of the figure names the section, table or figure that reports the result.

\subsection{The repricing effect}\label{sec:model}

Let the state $S_t$ of the market in ISP $t$ hold the conditions that the pricing rule takes as given, namely the net need for balancing energy before any rounding, the bids and the day-ahead price $p^{\mathrm{DA}}_t$. Let a pricing rule $f$ hold every step that turns this state into an imbalance price. These steps are the rounding of the need, the activation of bids, the definition of the direction and the price formula. The outcome is the spread $y(f, S_t) = |f(S_t) - p^{\mathrm{DA}}_t|$. A reform replaces the rule $f_0$ by $f_1$, and the state after the reform, $S_1$, differs from the state before it, $S_0$, because market parties respond and because other conditions change. The change in the mean spread then splits into two parts,
\begin{equation}\label{eq:general}
\Delta = \underbrace{E[y(f_1, S_1)] - E[y(f_0, S_1)]}_{\Delta_{\mathrm{rep}}} + \underbrace{E[y(f_0, S_1)] - E[y(f_0, S_0)]}_{\Delta_{\mathrm{res}}}.
\end{equation}

The repricing effect $\Delta_{\mathrm{rep}}$ compares the new and the old rule on the same state after the reform. The residual change $\Delta_{\mathrm{res}}$ compares the two states under the old rule, so it holds the market response together with every other change of the period. To isolate the market response inside the residual change, an evaluator still needs a comparison group, and Section~\ref{sec:estimation} uses NO and SE for this purpose.

The split is an accounting identity of the same form as the aggregate decompositions of labour economics, which construct a counterfactual outcome under one period's structure and another period's population \citep{dinardo1996labor,fortin2011decomposition}. Its term $E[y(f_0, S_1)]$ matches the constant-law definition of taxable income after a reform that redefines the tax base \citep[Section~3.4.5]{saez2012elasticity}. Unlike a wage structure, however, a pricing rule is published. So $E[y(f_0, S_1)]$ can be computed whenever the published data after the reform contain the inputs of the old rule. Elexon and Ofgem used this fact when they computed the British main price under the earlier calculation for the periods after the cash-out reform P305 of November 2015 \citep{elexon2017p305pir,ofgem2018ebscr}.

A rule can reprice through two channels, and public data then give one of four results. In the formula channel, the rule changes the price of ISPs that keep their direction. To compute the repricing effect, we apply the old formula to the published component prices after the reform, and the value is valid only if the same prices reproduce the old rule before the reform. If the inputs of either formula are not published, the repricing effect cannot be computed. In the direction channel, the rule changes which ISPs have a direction and which take the day-ahead price, and the old-rule price of a removed ISP is not observed, because the activations it would have had did not take place. The repricing effect is then identified when the TSO publishes the need that names the removed ISPs, and it is only bounded otherwise.

For a deadband, let $N_t$ be the net mFRR need of the zone in ISP $t$ before any rounding, in MW, and let $c$ be the size of the deadband. Let $R$ be the event $|N_t| \le c$, and let $s_0$ and $s_1$ be the shares of ISPs in $R$ without a direction before and after the change. The removed ISPs are the ISPs of $R$ that lose their direction, with a share of all ISPs of $q = \Pr(R)\,(s_1 - s_0)$, the in-band directed ISPs are those of $R$ that keep a direction, and the kept ISPs are those with $|N_t| > c$. We call assumption (i) that the deadband does not change the distribution of $N_t$. Under assumption (i), and if no ISP outside the removed group changes its status, the repricing effect is
\begin{equation}\label{eq:deadband}
\Delta_{\mathrm{rep}} = -q\,E[g_1^0 \mid R, \text{removed}],
\end{equation}
where $g_1^0$ is the spread that a removed ISP would have had after the change without the deadband. Like the split of a censored outcome by \citet{mcdonald1980uses}, Eq.~\eqref{eq:deadband} writes the effect as the share of affected units times their mean. The same form splits the mean day-ahead price difference between two Nordic zones into the share of congested hours times the mean difference in those hours \citep{phan2026structural}, so it describes a constraint between zones as well as a deadband.

The repricing effect is thus the spread that the removed ISPs lose because they take the day-ahead price, and the rule produces this loss by design, whatever the market does in the other ISPs. The residual change holds the change in the spread of the kept and the in-band directed ISPs and, under the parallel assumption, the assumed change of the removed ISPs, so it holds the market response together with every other change of the period. The two terms are accounting parts, not the causal paths of a mediation analysis. Because the need reflects the imbalances of the BRPs, assumption (i) excludes a response of imbalance volumes that moves ISPs into or out of the band. The counterfactual spread $g_1^0$ is not observed, so we report the repricing effect under two assumptions. The reference assumption keeps the former spread of the removed ISPs, and the parallel assumption lets it change like the spread of the kept ISPs.

What public data can identify depends on whether the TSO publishes the need. If $N_t$ is public for each ISP before rounding, it names the removed ISPs, so it identifies $q$ and, under either assumption, the repricing effect and the residual change. If the need is public only after rounding, as the Danish request is, identification also needs nearly every ISP of $R$ to lose its direction after the change ($s_1$ close to one), which Section~\ref{sec:traces} checks. If only prices and directions are public, they show how much the share of ISPs without a direction changed, but not which ISPs lost their direction. They then only bound the repricing effect, by assuming that the removed ISPs had either the largest or the smallest former spreads, as in the trimming bounds of \citet{lee2009training}. We report the bounds themselves, not a confidence interval for the bounded repricing effect, which \citet{imbens2004confidence} show needs a different construction than an interval for the bounds. Supplementary Section~\ref{S-sec:s_proof} states these results formally as Supplementary Proposition~\ref{S-prop:split} and Corollary~\ref{S-cor:identify}, and a difference-in-differences estimate of the spread, which recovers $\Delta_{\mathrm{rep}} + \Delta_{\mathrm{res}}$ net of the comparison group, includes the repricing effect.

Eq.~\eqref{eq:deadband} also shows when the repricing effect is large, because the effect is the product of two factors. The first factor, the share $q$, is large only if a rounded need removes the direction, and this depends on the rule that defines the direction. If the direction follows the zone's own need, a deadband on that need removes the direction. If the direction follows mFRR activations in a wider area, an ISP with a small own need keeps the direction of the area, so $q$ stays near zero. The second factor is the former spread of the removed ISPs, which need not be small. A zone that shares its mFRR price with zones that have large needs can meet a large price even when its own need is small.

\subsection{Data}\label{sec:datasources}

The imbalance prices come from eSett Open Data, which anyone can access without a user account \citep[Section~10.5]{esett2026nbshandbook}. For each zone and month, the single-price table (EXP14) gives the imbalance price, the mFRR and aFRR prices, the dominating direction and the components of the price in ISPs without direction. The day-ahead prices come from the ENTSO-E Transparency Platform \citep{eu2013transparency,entsoe2026transparencyplatform}.

For the Danish deadband, the need is the mFRR request that Energinet publishes for each Danish zone and ISP on its open Energi Data Service \citep{energinet2026mfrream}, and $N_t$ is the requested up volume minus the requested down volume. For the Finnish deadband, the need is Fingrid's estimate of the Finnish mFRR need, which Fingrid publishes through an interface that requires a free registered key \citep{fingrid2026mfrrneed}. From the same interface we use the Finnish direction, the activated mFRR and aFRR volumes and the net mFRR export \citep{fingrid2026mfrrdirection,fingrid2026mfrractivation,fingrid2026afrractivation}. Throughout, need denotes $N_t$, and request denotes the series that Energinet publishes.

The analysis window runs from 4 March 2025 00:00 UTC to 27 November 2026 00:00 UTC, and its \numIspsTotal{} zone-ISPs fill the 15-min grid in all 12 zones. The spread of a zone-ISP is the absolute difference between the imbalance price and the day-ahead price, in EUR/MWh. A directed ISP has an up or a down direction. The cleaning rules were fixed before any analysis, and they never change or drop an extreme price (Supplementary Section~\ref{S-sec:s_cleaning}). A cross-check of each eSett price against the price that the TSOs report to ENTSO-E finds \numAEightFiveDiffersTotal{} mismatches above 0.01~EUR/MWh in \numAEightFiveComparedTotal{} zone-ISPs.

\subsection{Estimation and inference}\label{sec:estimation}\label{sec:inference}

For each deadband we apply Eq.~\eqref{eq:deadband} with the published need. For the Danish deadband, $c = 25$~MW, the size that Energinet announced, and we pool DK1 and DK2 and also report each zone. For the Finnish deadband, $c = 50$~MW, the largest band that Fingrid announced. Fingrid does not publish the band of each ISP, so we also report $c = 10$ and $c = 25$~MW. The set $R$ holds the ISPs with $0 < |N_t| \le c$ before the change and with $|N_t| \le c$ after it, because the band moves small needs to zero. We fixed this definition, the share $q$ and the reference assumption after the first results of the split.

The windows are those of the pre-specified tests E1 and E2, which were fixed before any result. For the Danish deadband they are the 28 days before and the 84 days after 2 June 2025 10:00 UTC. For the Finnish deadband they are the 28 days before the band and the 78 days in which it applied. To compare the kept ISPs with zones without a deadband of their own, we use the five Norwegian zones for DK, as in E1, and SE and NO for FI. The kept-ISP change net of a comparison group is the change in the mean spread of the kept ISPs minus the change in the mean spread of the directed ISPs of the comparison zones.

Intervals are 95\% intervals from a bootstrap that resamples days within each window, with 1,000 draws. The day bootstrap treats days as independent, so its intervals may be too narrow when weather and prices persist over several days. The placebo dates of Section~\ref{sec:checks} suggest that this matters, because more of their intervals exclude zero than the nominal 5\% would allow. The intervals also describe only the variation within the windows of one event. Four checks of the Danish split address these limits in part. We vary the windows and apply the split at 14 monthly placebo dates and to a pseudo band of 25 to 50~MW that the deadband does not round. We also compare the distribution of the need in the kept ISPs before and after the change.

The pre-specified difference-in-differences test E1 estimates the change of the mean Danish spread against NO in the same windows. We compare its estimate with the split, and the panel of rule changes in Section~\ref{sec:panel} applies the same split to every dated rule change after the start of the EAM, and Supplementary Section~\ref{S-sec:s_panel} gives its design. The pass criteria of E1 and the other tests were committed to the project's version control before each result. The commits carry no third-party time stamp, and later criteria were written after earlier results were known, so we call the tests pre-specified rather than pre-registered.

The tests asked whether the deadbands and other rules changed the spread and the extreme prices, and most of them fail. A failed test is consistent with a wrong hypothesis and also with data that are too thin to show a true effect. The conclusions of this paper therefore rest on the split, which needs no such test, and the reading of the direction rule rests on the checks of Section~\ref{sec:why}. These checks include a rule swap, T2, whose criteria we wrote before its result and which computes what each rule would remove on the other country's prices. Supplementary Sections~\ref{S-sec:s_prereg} to~\ref{S-sec:extremes} report the tests, the pilots, their sensitivity analyses and the extreme prices (Supplementary Tables~\ref{S-tab:prereg} and~\ref{S-tab:extremes} and Supplementary Figure~\ref{S-fig:extremes}).

\section{Results and discussion}\label{sec:results}\label{sec:discussion}

\subsection{Same rule, different traces}\label{sec:traces}

\begin{figure}[tbp]
\centering
\begin{minipage}{\textwidth}\raggedright\textsf{\textbf{A}}\end{minipage}\\[-2pt]
\includegraphics[width=0.80\textwidth]{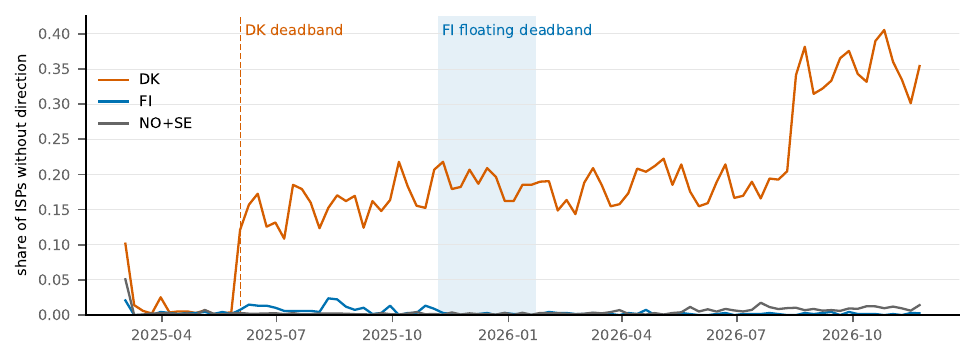}\\[4pt]
\begin{minipage}{\textwidth}\raggedright\textsf{\textbf{B}}\end{minipage}\\[-2pt]
\includegraphics[width=0.72\textwidth]{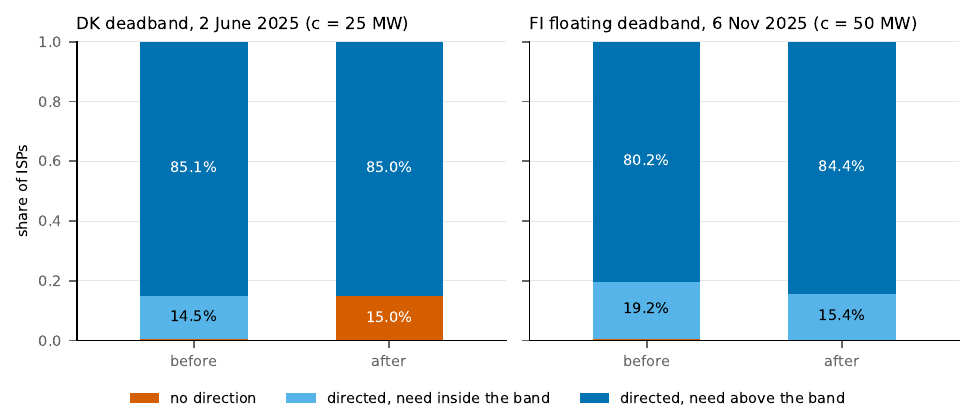}\\[4pt]
\begin{minipage}{\textwidth}\raggedright\textsf{\textbf{C}}\end{minipage}\\[-2pt]
\includegraphics[width=0.56\textwidth]{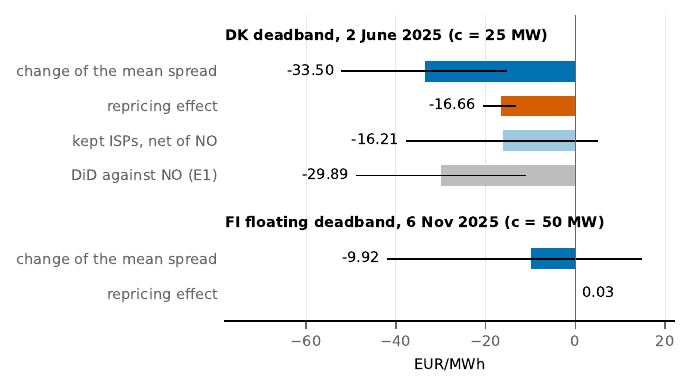}
\caption{Same rule, different traces. (A) Weekly share of ISPs without a dominating direction, with DK1 and DK2 pooled, FI, and the five Norwegian and four Swedish zones pooled, 4 March 2025 to 27 November 2026 (UTC, end exclusive). Weeks start on Monday 00:00 UTC. The dashed line marks the DK deadband of 2 June 2025 10:00 UTC, and the shaded span the FI floating deadband from 5 November 2025 22:00 to 22 January 2026 22:00 UTC. (B) Share of ISPs in three groups before and after each deadband, with DK1 and DK2 pooled. A directed ISP with a need of zero counts as inside the band. The need is the net mFRR request of Energinet for DK and Fingrid's estimate of the mFRR need for FI. The windows are the 28 days before and the 84 days after 2 June 2025 10:00 UTC for DK, and the 28 days before and the 78 days of the band from 5 November 2025 22:00 UTC for FI. (C) Split of the change in the mean spread, in EUR/MWh, with 95\% day-bootstrap intervals. Vermillion marks the repricing effect, dark blue the change of the mean spread, light blue the change in the kept ISPs net of NO, and grey the difference-in-differences (DiD) estimate of the pre-specified test E1. Without the need, the published prices and directions would bound the Danish repricing effect between $\numDkRulePartLargest$ and $\numDkRulePartSmallest$~EUR/MWh (Section~\ref{sec:model}). Panels B and C are not pre-specified.}
\label{fig:traces}
\end{figure}

A deadband rounds a small mFRR need to zero, so its first trace in the data is a rise in the share of ISPs without a dominating direction (Figure~\ref{fig:traces}A). In DK1 and DK2 pooled, this share rises in the week of the Danish deadband of 2 June 2025 and stays higher for the rest of the window. In the 28 days before and the 84 days after the change, the share rises from \numDkNoDirectionSharePre{} to \numDkNoDirectionSharePost{}, and the mean Danish spread falls from \numDkSpreadPre{} to \numDkSpreadPost{}~EUR/MWh, a change of $\numDkSpreadChange$~EUR/MWh [$\numDkReqChangeLow$, $\numDkReqChangeHigh$]. From August 2026 the Danish share rises again, because more Danish ISPs have a published request of zero, while a request of zero still maps to no direction (Supplementary Section~\ref{S-sec:s_dkchecks}). We found no official source for a change of the Danish deadband or direction rule in these months. The Finnish share, by contrast, shows no visible rise during the floating deadband, and the pooled share of the Norwegian and Swedish zones stays low throughout (Supplementary Figure~\ref{S-fig:nodirection} shows each zone).

The Energinet request names the removed ISPs (Section~\ref{sec:model}). In the pre window, \numDkReqRemovedShare{} [\numDkReqRemovedShareLow, \numDkReqRemovedShareHigh] of Danish ISPs had a direction and a need above 0 and up to 25~MW. After June 2025, the lowest monthly share of Danish ISPs with a request of zero that have no direction is \numDkMappingAfterZeroNoDirectionMin, and at most \numDkMappingAfterLargeNoDirectionMax{} of ISPs with a request above 25~MW lack one in any month. A rounded need thus removes the direction in Denmark, so $s_1$ is close to one and $q = \numDkReqQStar$ (Figure~\ref{fig:traces}B). The counts also agree in total, because the share without direction after the change, \numDkNoDirectionSharePost, is close to the share before it, \numDkNoDirectionSharePre, plus the removed share of \numDkReqRemovedShare.

Fingrid's estimate of the Finnish need gives the same quantities for the floating deadband. During the band, \numFiReqSmallSharePost{} [\numFiReqSmallSharePostLow, \numFiReqSmallSharePostHigh] of Finnish ISPs had a need above 0 and up to 50~MW, and \numFiReqSmallDirectedSharePost{} [\numFiReqSmallDirectedSharePostLow, \numFiReqSmallDirectedSharePostHigh] of them kept a direction (Figure~\ref{fig:traces}B). The share of ISPs in $R$ without direction even fell slightly, so $q = \numFiReqQStar$, a small negative value. The Finnish repricing effect is therefore $\numFiReqRulePart$~EUR/MWh [$\numFiReqRulePartLow$, $\numFiReqRulePartHigh$], against a change of the Finnish mean spread of $\numFiReqChange$~EUR/MWh [$\numFiReqChangeLow$, $\numFiReqChangeHigh$] (Figure~\ref{fig:traces}C). With bands of 10 and 25~MW, the repricing effect is $\numFiBandTenRulePart$ and $\numFiBandTwentyfiveRulePart$~EUR/MWh, so the result does not depend on the unpublished size of the band.

Assumption (i) does not hold exactly in Finland, because the share of ISPs with a small need fell from \numFiReqRSharePre{} before the band to \numFiReqSmallSharePost{} during it. With $s_1$ close to $s_0$, however, the repricing effect stays close to zero for any share of small-need ISPs, and computed from the change in the share without direction it is $\numFiReqRulePartShare$~EUR/MWh [$\numFiReqRulePartShareLow$, $\numFiReqRulePartShareHigh$]. Fingrid publishes its estimate of the need but not whether the band applied in each ISP, so the Finnish value describes the area rule together with the band as Fingrid announced it. Supplementary Section~\ref{S-sec:s_fikept} reports the change in the Finnish ISPs with a larger need.

\subsection{The Danish split}\label{sec:deadbands}

Under the reference assumption, the Danish repricing effect is $\numDkReqRulePart$~EUR/MWh [$\numDkReqRulePartLow$, $\numDkReqRulePartHigh$], about half of the change of $\numDkSpreadChange$~EUR/MWh (Figure~\ref{fig:traces}C). Under the parallel assumption, it is $\numDkReqRulePartParallel$~EUR/MWh [$\numDkReqRulePartParallelLow$, $\numDkReqRulePartParallelHigh$], so the deadband repriced between two fifths and one half of the change. These intervals come from the day bootstrap, which the checks of Section~\ref{sec:checks} suggest may be too narrow, so the uncertainty of each value may be larger than its interval shows. If the removed ISPs would have had $r$ times their former spread, the repricing effect changes by $\numDkReqRulePartPerTenthR$~EUR/MWh for each 0.1 of $r$, and it falls below a quarter of the change only if $r$ is below $\numDkReqRQuarterChange$. A method that E1 fixed in advance, which treats the removed ISPs as a random subset of the directed ISPs, gives $\numDkSpreadChangeMechanical$~EUR/MWh, inside the interval of the computation with the need. Without the need, the published prices and directions would only bound the repricing effect between $\numDkRulePartLargest$ and $\numDkRulePartSmallest$~EUR/MWh, so the published need narrows this range to the interval above.

The split holds in each Danish zone. In DK2 the repricing effect is $\numDkTwoReqRulePart$~EUR/MWh [$\numDkTwoReqRulePartLow$, $\numDkTwoReqRulePartHigh$] of a change of $\numDkTwoReqChange$~EUR/MWh, and in DK1 it is $\numDkOneReqRulePart$~EUR/MWh [$\numDkOneReqRulePartLow$, $\numDkOneReqRulePartHigh$] of a change of $\numDkOneReqChange$~EUR/MWh. In the ISPs with a need above 25~MW, where the published request still shows the need after the change, the data agree with assumption (i). The median need in these ISPs is \numDkReqKeptNeedMedianPre{}~MW before and \numDkReqKeptNeedMedianPost{}~MW after the change, and the Kolmogorov-Smirnov distance between the two distributions is \numDkReqKeptNeedKs{}.

The residual change is $\numDkReqDirectedPart$~EUR/MWh [$\numDkReqDirectedPartLow$, $\numDkReqDirectedPartHigh$] under the reference assumption. In the kept ISPs, the mean spread changes by $\numDkReqKeptChange$~EUR/MWh [$\numDkReqKeptChangeLow$, $\numDkReqKeptChangeHigh$], and net of the directed ISPs of NO it changes by $\numDkReqKeptVsNo$~EUR/MWh [$\numDkReqKeptVsNoLow$, $\numDkReqKeptVsNoHigh$]. Section~\ref{sec:did} shows that changes of this size also occur at placebo dates. The data therefore do not determine the part of the residual change that the deadband caused, nor the sign of the market response to the deadband.

\subsection{Why: the direction rule}\label{sec:why}

Eq.~\eqref{eq:deadband} writes the repricing effect as the share of removed ISPs times their former spread, and the direction rule sets the first factor. In the Danish windows, Energinet set the direction of each zone by the request of that zone, so a rounded request removed the direction. The Danish data match this rule, because after the change the lowest monthly share of Danish ISPs with a request of zero that have no direction is \numDkMappingAfterZeroNoDirectionMin (Supplementary Section~\ref{S-sec:s_dkchecks}). Fingrid sets the Finnish direction by mFRR activations in the uncongested area that contains Finland, so a small Finnish need should leave the direction of the area in place. Table~\ref{tab:fidirection} checks this rule in the Finnish data.

\begin{table}[tbp]
\centering
\caption{What sets the Finnish direction during the floating deadband. Directed FI ISPs from 5 November 2025 22:00 UTC to 22 January 2026 22:00 UTC, by the size of Fingrid's mFRR need $N_t$. Each row gives the share of directed ISPs whose eSett direction has the sign of a published Fingrid series, among the ISPs in which the series is not zero, with 95\% day-bootstrap intervals. The chance column gives the agreement expected on the same ISPs if the direction and the sign of the series were independent, so it is the base rate of each row. Down volumes enter with a negative sign. Not pre-specified.}
\label{tab:fidirection}
\footnotesize
\begin{tabular}{@{}>{\raggedright\arraybackslash}p{0.33\textwidth}llll@{}}
\toprule
 & \multicolumn{2}{l}{$0 < |N_t| \le 50$~MW} & \multicolumn{2}{l}{$|N_t| > 50$~MW} \\
Series (Fingrid dataset) & Agreement & Chance & Agreement & Chance \\
\midrule
Net mFRR activated in Finland, maximum quarter-hour power (375, 376) & \numFiDirSmallMfrrAgreement{} [\numFiDirSmallMfrrAgreementLow, \numFiDirSmallMfrrAgreementHigh] & \numFiDirSmallMfrrChance & \numFiDirLargeMfrrAgreement{} [\numFiDirLargeMfrrAgreementLow, \numFiDirLargeMfrrAgreementHigh] & \numFiDirLargeMfrrChance \\
Own mFRR need (377) & \numFiDirSmallNeedAgreement{} [\numFiDirSmallNeedAgreementLow, \numFiDirSmallNeedAgreementHigh] & \numFiDirSmallNeedChance & \numFiDirLargeNeedAgreement{} [\numFiDirLargeNeedAgreementLow, \numFiDirLargeNeedAgreementHigh] & \numFiDirLargeNeedChance \\
Own need plus net mFRR export (377, 381) & \numFiDirSmallNeedExportAgreement{} [\numFiDirSmallNeedExportAgreementLow, \numFiDirSmallNeedExportAgreementHigh] & \numFiDirSmallNeedExportChance & & \\
Net mFRR export (381) & \numFiDirSmallExportAgreement{} [\numFiDirSmallExportAgreementLow, \numFiDirSmallExportAgreementHigh] & \numFiDirSmallExportChance & & \\
Net aFRR energy (349, 350, 353, 354) & \numFiDirSmallAfrrAgreement{} [\numFiDirSmallAfrrAgreementLow, \numFiDirSmallAfrrAgreementHigh] & \numFiDirSmallAfrrChance & & \\
\bottomrule
\end{tabular}
\end{table}

The eSett direction equals Fingrid's published direction in every ISP of the band, because eSett takes the Finnish direction from Fingrid. In the \numFiDirSmallIsps{} directed ISPs with a small need and a non-zero series, the direction has the sign of the net mFRR activated in Finland in \numFiDirSmallMfrrAgreement{} of cases, against \numFiDirSmallMfrrChance{} expected by chance. It has the sign of the own need in only \numFiDirSmallNeedAgreement{}, slightly above the \numFiDirSmallNeedChance{} expected by chance. The agreement with Finnish activations is incomplete for two reasons. The uncongested area that sets the direction can extend beyond Finland, and the published activation series give the maximum power in each quarter hour rather than the energy of the ISP. Finland exported or imported mFRR energy in \numFiDirSmallExportNonzero{} of these ISPs, with the direction following the net export in \numFiDirSmallExportAgreement{} of them, while the net aFRR energy, which the rule does not use, agrees in only \numFiDirSmallAfrrAgreement{}.

The Finnish data are therefore consistent with the area rule. A test that swaps the two rules, T2, computes what each direction rule would remove on the other country's observed prices, with criteria that we wrote before its result (Supplementary Section~\ref{S-sec:s_mechanism} and Table~\ref{S-tab:mechanism}). The interval of the actual Danish value differs slightly from Section~\ref{sec:deadbands}, because the T2 run draws its own bootstrap samples. Under the Finnish rule, a Danish ISP without a direction takes the direction of a Nordic zone with which it shares the mFRR price, and the Danish repricing effect falls from $\numMechTtwoDkActual$ [$\numMechTtwoDkActualLow$, $\numMechTtwoDkActualHigh$] to $\numMechTtwoDkCounterfactual$~EUR/MWh [$\numMechTtwoDkCounterfactualLow$, $\numMechTtwoDkCounterfactualHigh$].

The Danish half of the test is empirical, because its result depends on how often the removed Danish ISPs shared their price with a zone that had a direction. The Finnish half follows from the definitions, because a Danish-style rule removes the direction of every Finnish ISP in the band, and it gives $\numMechTtwoFiCounterfactual$~EUR/MWh [$\numMechTtwoFiCounterfactualLow$, $\numMechTtwoFiCounterfactualHigh$] instead of $\numMechTtwoFiActual$~EUR/MWh. T2 uses the prices that the actual rules produced, so it shows what the direction rule alone does to the share of removed ISPs, not what the market would have done under the other rule.

A second test, T1, asked whether Finland follows its own need only when its day-ahead price splits from Sweden. Its first part passes by only \numMechToneADiff{} percentage points and its second part fails, so T1 fails as a whole, possibly because day-ahead coupling is a noisy measure of isolation in the balancing market. A secondary classification by mFRR price sharing, which carries no verdict, points in the predicted direction (Supplementary Section~\ref{S-sec:s_mechanism}). Under either swapped rule, some ISPs outside the band would also change direction, and T2 does not compute their prices. The two bands also differ in design, season and market conditions, so the data are consistent with the direction rule as the main source of the difference but do not exclude these other sources. For the same reason we compare the repricing effects of the two bands but not their residual changes.

The second factor is the former spread of the removed ISPs. Before the change, the removed Danish ISPs had a mean spread of \numDkReqRemovedMean{} [\numDkReqRemovedMeanLow, \numDkReqRemovedMeanHigh]~EUR/MWh, against \numDkReqKeptMeanPre~EUR/MWh for the ISPs with a need above 25~MW, so the removed ISPs did not have smaller spreads than the kept ISPs. They had, however, the smallest needs. Test T4 asked whether price sharing explains this, and removed ISPs whose zone shared its mFRR price with another Nordic zone had a mean spread of \numMechTfourRemovedMeanShared{}~EUR/MWh, against \numMechTfourRemovedMeanNotShared{}~EUR/MWh for the others. The interval of this difference, [$\numMechTfourRemovedDiffLow$, \numMechTfourRemovedDiffHigh]~EUR/MWh, includes zero, so T4 fails, and price sharing remains a possible but not an established reason for the large former spreads.

\subsection{What a difference-in-differences estimate concludes}\label{sec:did}\label{sec:robust}

The pre-specified test E1 compared DK with the five Norwegian zones in the same windows, the canonical two-period, two-group design that general difference-in-differences frameworks for staggered treatment timing reduce to when there is a single event \citep{callaway2021difference}. The spread also fell in NO, from \numNoSpreadPre{} to \numNoSpreadPost{}~EUR/MWh. In the second round of E1, the difference-in-differences estimate against NO is $\numEOneRoundTwoSpread$~EUR/MWh [$\numEOneRoundTwoSpreadLow$, $\numEOneRoundTwoSpreadHigh$] and passes its criterion. An evaluation that read this estimate as the effect of the deadband on the market would credit the deadband with a fall of about this size, of which $\numDkReqRulePart$~EUR/MWh is the repricing effect. E1 itself also reported the change in the share without direction, so this reading goes beyond the test. The estimate measures how the Danish spread changed relative to the Norwegian spread, so it includes the repricing effect and does not measure the market response.

The estimate is not established even as a measure of the total change. On the median spread it is $\numDidMedianVsNo$~EUR/MWh [$\numDidMedianVsNoLow$, $\numDidMedianVsNoHigh$], less than half of the estimate on the mean. The repricing effect of Eq.~\eqref{eq:deadband} is a share times a mean, so it splits the change in the mean spread and has no counterpart for the median, which does not add over groups of ISPs. E1 also fails overall in its third round, which added FI as a comparison and placebo dates after the start of the EAM. DK and NO also share mFRR prices in part, so a rule in one zone can move the spread of the other. Supplementary Section~\ref{S-sec:s_robust} and Supplementary Table~\ref{S-tab:robust} report further summaries of the comparison.

Against NO, the event-study estimates of the three weeks before the deadband are \numPretrendVsNoWeekMinusFour, \numPretrendVsNoWeekMinusThree{} and \numPretrendVsNoWeekMinusTwo~EUR/MWh. Relative to NO, the Danish spread in the reference week $-1$ was thus below that of each earlier week, by amounts close to the size of the estimate. Only the interval for week $-3$, [\numPretrendVsNoWeekMinusThreeLow, \numPretrendVsNoWeekMinusThreeHigh]~EUR/MWh, excludes zero, and against FI no interval of the three weeks excludes zero. Even a pre-trend test without a difference would not establish parallel trends, because such tests often have low power \citep{roth2022pretest,rambachan2023more}. No dated Norwegian rule change falls inside the windows, but the Swedish tolerance band for direct activations of 18 June 2025 can reach NO through shared mFRR prices. In Finland, the aFRR price carried a sign error from 6 May 2025, which eSett corrected in the data that we use, and aFRR exchange with Estonia opened on 7 May 2025 (Table~\ref{tab:timeline}), so these changes can affect the comparison with FI.

\subsection{Checks of the split}\label{sec:checks}

\begin{figure}[tbp]
\centering
\includegraphics[width=\textwidth]{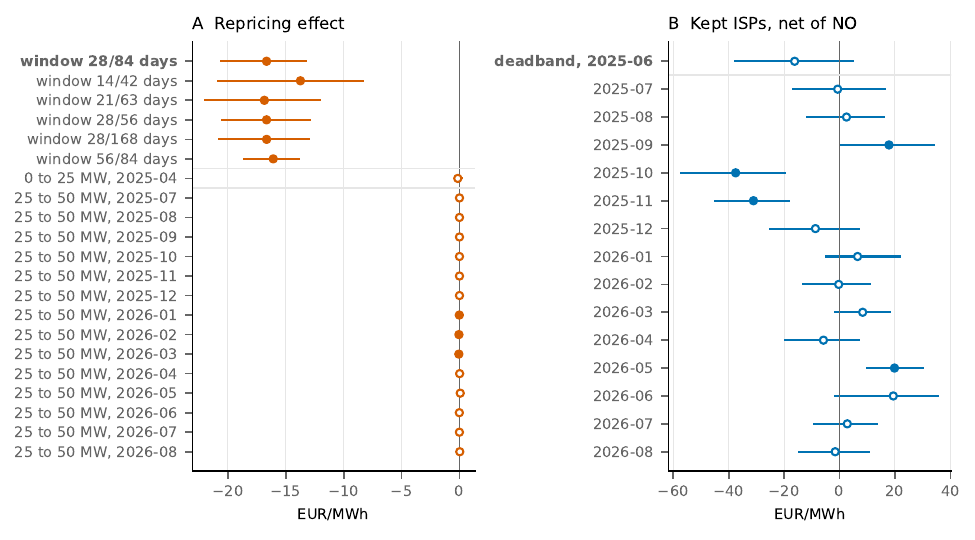}
\caption{Checks of the Danish split. (A) Repricing effect at the deadband for six pairs of pre and post windows in days, for the band of 0 to 25~MW at a date in April 2025 before the deadband, and for a pseudo band of 25 to 50~MW at 14 monthly placebo dates. (B) Change in the mean spread of the Danish ISPs that keep a direction, net of the directed ISPs of NO, at the deadband with the main windows and at the 14 monthly placebo dates. Points with 95\% day-bootstrap intervals, in EUR/MWh. Open points mark intervals that include zero and filled points intervals that exclude it. Vermillion marks the repricing effect and blue the kept ISPs, as in Figure~\ref{fig:traces}C. Not pre-specified.}
\label{fig:splitchecks}
\end{figure}

The placebo dates show how often changes of the Danish size occur without a change of the deadband. At the \numDkPlaceboDates{} monthly dates, the change of the kept-ISP spread net of NO ranges from $\numDkPlaceboKeptVsNoMin$ to $\numDkPlaceboKeptVsNoMax$~EUR/MWh (Figure~\ref{fig:splitchecks}B). It is at least as large in absolute value as at the deadband at \numDkPlaceboKeptVsNoAtLeastMain{} of \numDkPlaceboDates{} dates, although most of these windows contain other rule changes of Table~\ref{tab:timeline}. At \numDkPlaceboKeptVsNoExcludingZero{} of the \numDkPlaceboDates{} dates the interval excludes zero, more often than the nominal 5\% of a valid interval would allow. This count suggests that the day-bootstrap intervals are too narrow, although some of these values may be true effects of the other rule changes that Supplementary Section~\ref{S-sec:s_dkchecks} names for each window.

The repricing effect itself is stable. Over six choices of windows it lies between $\numDkWindowRulePartMin$ and $\numDkWindowRulePartMax$~EUR/MWh (Figure~\ref{fig:splitchecks}A). With a pseudo band of 25 to 50~MW, which the deadband does not round, it lies between $\numDkPseudoRulePartMin$ and $\numDkPseudoRulePartMax$~EUR/MWh at the monthly dates. With the true band at a date in April 2025, before the deadband, it is $\numDkPseudoPreRulePart$~EUR/MWh [$\numDkPseudoPreRulePartLow$, $\numDkPseudoPreRulePartHigh$]. These two checks test the definition of $q$ rather than the unobserved spread of the removed ISPs. Their values stay small next to the Danish repricing effect, although the interval excludes zero at \numDkPseudoRulePartExcludingZero{} of the \numDkPseudoDates{} pseudo-band dates.

\subsection{Which rule changes public data can evaluate}\label{sec:panel}

The split of Eq.~\eqref{eq:general} applies to every rule change that alters how the Nordic imbalance price is computed. Table~\ref{tab:panel} reports what the public data allow for the \numPanelCountMapped{} dated changes of a pricing or direction rule in Table~\ref{tab:timeline}. The public data identify the repricing effect of the two deadbands, because Energinet and Fingrid publish the need that names the repriced ISPs, and of the Danish direction rule of March 2026, because Energinet also publishes the satisfied demand that sets the new direction. We found no such series for the Norwegian and Swedish zones on the TSOs' data pages or on the ENTSO-E Transparency Platform. On this platform, requests for balancing capacity and exchanged balancing volumes on the Nordic borders returned data in \numBorderBalancingRequestsWithData{} of \numBorderBalancingRequests{} requests on one day, while the same requests on three Continental borders returned data in \numControlBalancingRequestsWithData{} of \numControlBalancingRequests{}.

\begin{table}[tbp]
\centering
\caption{The repricing effect across the dated Nordic rule changes, in EUR/MWh. $\Delta$ is the change of the mean spread of the treated zones, with 95\% day-bootstrap intervals, and $u$ the share of ISPs without direction before and after the change. The note below the table defines each status. Not pre-specified.}
\label{tab:panel}
\footnotesize
\begin{tabular}{@{}>{\raggedright\arraybackslash}p{0.24\textwidth}>{\raggedright\arraybackslash}p{0.10\textwidth}>{\raggedright\arraybackslash}p{0.17\textwidth}>{\raggedright\arraybackslash}p{0.10\textwidth}>{\raggedright\arraybackslash}p{0.26\textwidth}@{}}
\toprule
Rule change (zones) & Status & $\Delta$ & $u$ before, after & Repricing effect \\
\midrule
DK deadband, 2 Jun 2025 (DK1, DK2) & identified & $\numPanelDkBandDelta$ [$\numPanelDkBandDeltaLow$, $\numPanelDkBandDeltaHigh$] & \numPanelDkBandSZero, \numPanelDkBandSOne & $\numDkReqRulePart$ [$\numDkReqRulePartLow$, $\numDkReqRulePartHigh$], inside the public-data bounds of $\numPanelDkBandBoundLow$ to $\numPanelDkBandBoundHigh$ \\
FI floating deadband, 6 Nov 2025 (FI) & identified & $\numPanelFiBandDelta$ [$\numPanelFiBandDeltaLow$, $\numPanelFiBandDeltaHigh$] & \numPanelFiBandSZero, \numPanelFiBandSOne & $\numFiReqRulePart$ [$\numFiReqRulePartLow$, $\numFiReqRulePartHigh$] \\
DK direction by satisfied demand, 4 Mar 2026 (DK1, DK2) & bounded in the panel, identified by test T3 & $\numPanelDkDemandDelta$ [$\numPanelDkDemandDeltaLow$, $\numPanelDkDemandDeltaHigh$] & \numPanelDkDemandSZero, \numPanelDkDemandSOne & $\numPanelDkDemandBoundLow$ to $\numPanelDkDemandBoundHigh$, and $\numMechTthreeRepricingTotal$ [$\numMechTthreeRepricingTotalLow$, $\numMechTthreeRepricingTotalHigh$] with the published satisfied demand (test T3) \\
NO deadband, May 2026 (NO1 to NO5) & bounded & $\numPanelNoBandDelta$ [$\numPanelNoBandDeltaLow$, $\numPanelNoBandDeltaHigh$] & \numPanelNoBandSZero, \numPanelNoBandSOne & $\numPanelNoBandBoundLow$ to $\numPanelNoBandBoundHigh$ \\
SE tolerance band, scheduled, 7 Oct 2025 (SE1 to SE4) & bounded & $\numPanelSeScheduledDelta$ [$\numPanelSeScheduledDeltaLow$, $\numPanelSeScheduledDeltaHigh$] & \numPanelSeScheduledSZero, \numPanelSeScheduledSOne & $\numPanelSeScheduledBoundLow$ to $\numPanelSeScheduledBoundHigh$ \\
SE tolerance band, direct, 18 Jun 2025 (SE1 to SE4) & bounded & $\numPanelSeDirectDelta$ [$\numPanelSeDirectDeltaLow$, $\numPanelSeDirectDeltaHigh$] & \numPanelSeDirectSZero, \numPanelSeDirectSOne & 0 in the direction channel, formula channel not assessed \\
FI floating deadband off, 23 Jan 2026 (FI) & bounded & $\numPanelFiBandOffDelta$ [$\numPanelFiBandOffDeltaLow$, $\numPanelFiBandOffDeltaHigh$] & \numPanelFiBandOffSZero, \numPanelFiBandOffSOne & $\numPanelFiBandOffBoundLow$ to $\numPanelFiBandOffBoundHigh$ \\
NO price-elastic demand, 16 Apr 2026 (NO1 to NO5) & bounded & $\numPanelNoElasticDelta$ [$\numPanelNoElasticDeltaLow$, $\numPanelNoElasticDeltaHigh$] & \numPanelNoElasticSZero, \numPanelNoElasticSOne & 0 in the direction channel, formula channel not assessed \\
DK price model as in FI, 19 Mar 2025 (DK1, DK2) & computed, rule not validated & $\numPanelDkModelDelta$ [$\numPanelDkModelDeltaLow$, $\numPanelDkModelDeltaHigh$] & \numPanelDkModelSZero, \numPanelDkModelSOne & $\numPanelDkModelFormPostMfrr$ [$\numPanelDkModelFormPostMfrrLow$, $\numPanelDkModelFormPostMfrrHigh$] on the ISPs after, $\numPanelDkModelFormPreDownMfrr$ to $\numPanelDkModelFormPreDownMin$ on the ISPs before, with the old rule reproducing \numPanelDkModelCheckOldPreMfrr{} of prices \\
FI volume-weighted price, 1 Jun 2026 (FI) & computed, rule not validated & $\numPanelFiWeightedDelta$ [$\numPanelFiWeightedDeltaLow$, $\numPanelFiWeightedDeltaHigh$] & \numPanelFiWeightedSZero, \numPanelFiWeightedSOne & $\numPanelFiWeightedFormPostDownMin$ to $\numPanelFiWeightedFormPostDownMfrr$ on the ISPs after, by the reading of the old down price \\
SE ex-post re-pricing, 25 Apr 2025 (SE1 to SE4) & not computable & $\numPanelSeRepricingDelta$ [$\numPanelSeRepricingDeltaLow$, $\numPanelSeRepricingDeltaHigh$] & \numPanelSeRepricingSZero, \numPanelSeRepricingSOne & inputs not public \\
FI last-bid price, 3 Sep 2025 (FI) & not computable & $\numPanelFiLastBidDelta$ [$\numPanelFiLastBidDeltaLow$, $\numPanelFiLastBidDeltaHigh$] & \numPanelFiLastBidSZero, \numPanelFiLastBidSOne & inputs not public \\
Nordic mFRR price algorithm, 25 Nov 2025 (all) & not computable & $\numPanelAlgorithmDelta$ [$\numPanelAlgorithmDeltaLow$, $\numPanelAlgorithmDeltaHigh$] & \numPanelAlgorithmSZero, \numPanelAlgorithmSOne & inputs not public \\
End of manual price corrections, 8 Dec 2025 (all) & not computable & $\numPanelCorrectionsDelta$ [$\numPanelCorrectionsDeltaLow$, $\numPanelCorrectionsDeltaHigh$] & \numPanelCorrectionsSZero, \numPanelCorrectionsSOne & inputs not public \\
\bottomrule
\end{tabular}
\par\smallskip\begin{minipage}{\textwidth}\scriptsize Identified: the published need names the repriced ISPs (Sections~\ref{sec:traces} and~\ref{sec:deadbands}). Bounded: trimming bounds of Section~\ref{sec:model} on the direction channel, averaged over the treated zones, with 0 where no zone's share without direction rises. Computed, rule not validated: the old and the new formula applied to the published component prices of the same ISPs, where the prices before the change do not reproduce the old rule closely enough to fix the size. Not computable: the old or the new formula needs data that are not public. The Danish direction rule of March 2026 counts as bounded in the panel, and test T3 of Section~\ref{sec:why} identifies it with the published satisfied demand. The panel uses its own balanced panel, zone-averaged bounds and seeds, so the values in the two deadband rows differ slightly from Sections~\ref{sec:traces} and~\ref{sec:deadbands}. For the Danish direction rule of March 2026, the first entry is a bound and the second is the value that test T3 identifies, so the two entries do not estimate the same quantity twice.\end{minipage}
\end{table}

For the other rules the public data give bounds, unvalidated values or nothing. Around Energinet's new direction rule of 4 March 2026, the share of Danish ISPs without direction rose from \numPanelDkDemandSZero{} to \numPanelDkDemandSOne, and the panel bounds the repricing effect between $\numPanelDkDemandBoundLow$ and $\numPanelDkDemandBoundHigh$~EUR/MWh. The lower end is about a quarter of the Danish mean spread before the change. These bounds cover only removals, and they treat the whole rise in the share as the work of the rule. Test T3 uses the published satisfied demand to split the rule into the ISPs whose direction it removed, added or flipped. The rule left the direction unchanged in \numMechTthreeShareUnchanged{} of Danish zone-ISPs, so most of the rise in the share came from the state of the market rather than from the rule. The repricing effect of the rule is $\numMechTthreeRepricingTotal$~EUR/MWh [$\numMechTthreeRepricingTotalLow$, $\numMechTthreeRepricingTotalHigh$], and its removal part, $\numMechTthreePartRemoved$~EUR/MWh, lies inside the bounds, which here overstate the effect by far.

After the Norwegian deadband the share rose only from \numPanelNoBandSZero{} to \numPanelNoBandSOne, and the bounds stay within $\numPanelNoBandBoundLow$~EUR/MWh (Supplementary Section~\ref{S-sec:s_nobounds}). The Swedish tolerance bands and the Norwegian price-elastic demand left the share almost unchanged. For two formula changes the old rule can be applied to published prices, but the published prices before each change do not reproduce the old rule closely enough to establish a value (Supplementary Section~\ref{S-sec:s_formula}). For \numPanelCountNotComputable{} changes the public series do not contain the inputs of the old or the new formula, so no value can be computed.

\subsection{The same problem outside the Nordic countries}\label{sec:reforms}

Reforms of imbalance and settlement prices elsewhere have also changed the formula or the direction that sets the price, and Table~\ref{tab:reforms} lists four of them. The table argues from the rules and from the analyses of regulators, not from estimates, because we did not assemble the data of these markets.

\begin{table}[tbp]
\centering
\caption{Reforms of imbalance and settlement prices outside the Nordic countries in which the rule changes how the measured price is computed. Formula channel: the rule changes the price of periods with the same state. Direction channel: the rule changes which periods set the price side or take a reference price.}
\label{tab:reforms}
\footnotesize
\begin{tabular}{@{}>{\raggedright\arraybackslash}p{0.16\textwidth}>{\raggedright\arraybackslash}p{0.34\textwidth}>{\raggedright\arraybackslash}p{0.13\textwidth}>{\raggedright\arraybackslash}p{0.29\textwidth}@{}}
\toprule
Market, date & Change of the price rule & Channel & Old rule on the state after the reform \\
\midrule
Great Britain, 5 Nov 2015 & Cash-out reform P305, in which the main price averages the most expensive 50~MWh of balancing actions instead of 500~MWh, a single price replaces the dual price, and reserve scarcity pricing and further reserve actions enter the price \citep{ofgem2015p305,elexon2017p305pir} & formula and direction & main price computed by Elexon and Ofgem from settlement data that Elexon holds \citep{elexon2017p305pir,ofgem2018ebscr} \\
Germany, Feb 2020 to Aug 2021 & Balancing energy price (reBAP) with a scarcity surcharge in quarter-hours where the balance of the grid control cooperation exceeds 80\% of contracted reserve, a coupling to a quarter-hour intraday index with a margin from July 2020, and a scarcity floor and cap from 80\% of dimensioned reserve from August 2021 \citep{bnetza2020bk619552,bnetza2021bk620345,bnetza2022bk621192} & formula & not reported, and the TSOs applied the revised coupling and the scarcity surcharge then in force to January 2018 to February 2020, the other order \citep{bnetza2021bk620345} \\
Australia, 1 Oct 2021 & Five-minute settlement replaces the 30-minute average settlement price \citep{aemo2022qed} & formula & estimated by AEMO for the revenue of South Australian batteries, with the same five-minute prices and dispatch \citep{aemo2022qed} \\
EU, decided in 2020 & Harmonised imbalance settlement with single pricing by default, the price side set by the activated direction when only one direction is activated, and a national value of avoided activation in ISPs without activation \citep{acer2020ish} & formula and direction & national, not assessed here \\
\bottomrule
\end{tabular}
\end{table}

In the British case the formula moved the mean price against the before-and-after change. The mean imbalance price fell from \pounds\numReformGbMeanPriceBefore{} to \pounds\numReformGbMeanPriceAfter{} per MWh between the two years before and the two years after P305 \citep[Table~1]{ofgem2018ebscr}. For the same settlement periods after the reform, however, the main price is \pounds\numReformGbOldFormulaAfter{} under the old and \pounds\numReformGbNewFormulaAfter{} under the new calculation \citep[Table~7]{ofgem2018ebscr}. A before-and-after comparison would thus credit the reform with a fall that its own formula did not produce. The European methodology also leaves the price of ISPs without activation to a national value \citep[Art.~10]{acer2020decision18annexi}, so a national rule that changes which ISPs fall in this set reprices them.

The evidence rests on two deadbands, and its claims are scoped to that number. The split of Eq.~\eqref{eq:general} is an accounting identity, so its validity does not depend on the number of events. Its size depends on the share of ISPs that a rule reprices and on their spreads, and the two deadbands show that these differ between rules of one kind. The two events therefore do not estimate a typical repricing effect of balancing reforms. They show that the direction rule decides whether a deadband reprices a large or a negligible share of ISPs, and Table~\ref{tab:panel} shows for which of the \numPanelCountMapped{} mapped Nordic rule changes public data identify the repricing effect, bound it, compute it with an old rule they do not validate, or cannot compute it. The policy implications of Section~\ref{sec:conclusion} follow from this mechanism and from the data gaps of Table~\ref{tab:panel}, not from a transfer of the Danish value to other markets.

\subsection{Limits}\label{sec:limits}

The paper measures how much of a price change a rule produces on the same market state, and when public data allow this measurement. The study does not show that a deadband improved the market, lowered the cost of balancing or changed the behaviour of BRPs. Within this scope, we see five limits.

First, each country provides one event in one season, and Fingrid does not publish whether its band applied in each ISP, so the values describe these two deadbands and extend to others only through the conditions of Section~\ref{sec:model}. Second, the repricing effect rests on an assumption about the spreads that the removed ISPs would have had, which no data show, so we report it under two assumptions and give its sensitivity to this choice. Third, assumption (i) excludes a response of imbalance volumes, and the data can check assumption (i) in Denmark only for needs above 25~MW. Fourth, the rule changes overlap and the zones share prices, so no comparison isolates the market response in the kept and in-band directed ISPs. Finally, short and long BRPs face the same price, so the data do not show who bears or gains from the repricing. Supplementary Section~\ref{S-sec:s_limits} lists further limits of the data and the interface checks.

\section{Conclusions and policy implications}\label{sec:conclusion}\label{sec:publish}\label{sec:interfaces}

Some balancing market reforms change the rule that computes the price itself, and a deadband is such a rule. It treats a small need for balancing energy as zero, and a settlement period without a need then takes the day-ahead price, so the gap between the imbalance price and the day-ahead price in that period becomes zero by rule. Denmark and Finland introduced similar deadbands in 2025, yet in Denmark \numDkReqRemovedShare{} of settlement periods lost their direction and settled at the day-ahead price, while in Finland almost no settlement period lost its direction. In Denmark this rule alone accounts for two fifths to one half of the fall in the mean gap between the two prices, and in Finland it changed the mean gap by \numFiReqRulePart~EUR/MWh. The data are consistent with the difference lying mainly in how each system operator decides whether a period needs balancing, although the two bands also differ in design and season. Energinet looked at each Danish zone's own need, while Fingrid looks at balancing activations in the wider area that contains Finland, and the two deadbands had different repricing effects.

For the evaluation of a reform, a before-and-after comparison, or a comparison with a neighbouring market, measures the total change in prices. When the reform changes how prices are computed, this total includes a part that the new rule produces even if no market party changes its behaviour. In the Danish case, a standard comparison with Norway credits the deadband with a change of $\numEOneRoundTwoSpread$~EUR/MWh in the mean gap, about twice the part that the rule alone produces. The data do not show how much of the rest the deadband caused. An evaluation that asks whether market parties responded should therefore first remove the part that the rule itself produces. Without this step, the evaluation may mistake a change in accounting for a change in behaviour.

For the design and announcement of rules, the effect of a deadband depends on two things that the system operator already knows, namely how it decides the direction of a period and how its zone shares prices with its neighbours. For a deadband on a need that it already measures, a system operator can therefore compute the price effect of the rule before the rule takes effect and publish this estimate with the announcement. The step matters for the Nordic connection to the European balancing platform MARI, which is expected after the summer of 2027, because Fingrid keeps its area-based direction rule only until then \citep{fingrid2026imbalancepricing,nbm2026maritimeline}. If the Nordic direction rules change with MARI, the price effect of every existing deadband changes with them, so each system operator should publish the effect of its new direction rule before the connection.

In market monitoring, reports often track the gap between imbalance and day-ahead prices as a sign of how well balancing works \citep{acer2026mmrintegration,compasslexecon2026ishm}. When the price rules differ between periods or between countries, this gap mixes the rules with market outcomes, although we did not examine how existing reports read the gap. In Norway and Sweden the imbalance price equals the balancing energy price in all but a handful of the periods with a direction. In one Danish zone it does so in only \numMfrrShareWindowMinZone{} (Supplementary Section~\ref{S-sec:formation}), because the Danish and Finnish rules also use a second reserve price. Monitoring reports could therefore keep a dated record of the price rules in each country and compare the gap only across periods with the same rules, or after removing the part that a rule change produces.

For the data that system operators publish, the residual change holds the market response, and the public sources that we checked separate it from the repricing effect only for the two deadbands and the Danish direction rule of 2026, because only Energinet and Fingrid publish the input that names the repriced periods (Supplementary Section~\ref{S-sec:s_api}). For the other Nordic rule changes, public data give only a range, an unvalidated value or nothing. Three published items would let an outside evaluator do this work for any zone.
\begin{enumerate}
\item The balancing need of each zone and settlement period, before any rounding, in every Nordic country and on the central European transparency platform that Regulation 543/2013 established \citep{eu2013transparency}.
\item The rule that sets the direction of each zone, with the date of every change, and the bid that set the price in each period, with the zone in which it was offered.
\item A machine-readable record of every balancing and imbalance price rule and parameter, such as the size of a deadband, with the first period in which each value applies, for example as part of the settlement handbook that eSett already publishes.
\end{enumerate}

These data already exist inside the system operators, the activation platform and eSett, which computes every price \citep{nbm2024algorithmmemo,esett2026nbshandbook}. European law already requires each system operator to publish information on all balancing energy bids \citep[Art.~12(3)]{eu2017ebgl}. A Danish series of imbalance volumes would add a test of whether market parties changed their positions, which the price data alone cannot show.

These implications rest on two events, one in each country, and on rules whose effect the published need makes measurable. The study does not show that either deadband improved or worsened balancing, and it does not show who gains or loses from the repricing, because short and long market parties face the same price. A lower spread is also not good in itself, because a period that takes the day-ahead price adds no cost to a deviation from the schedule, so by design the Danish deadband removed this incentive in the periods it repriced, whatever market parties did. What the study shows is narrower, and it concerns the first step of any evaluation. Before a regulator reads a price change as a market response, the regulator should know how much of the change the rule itself produced.

\section*{Data availability}
All data used are public, and imbalance prices, balancing prices and the dominating direction are from eSett Open Data (\url{https://opendata.esett.com}). Day-ahead prices, imbalance prices for cross-checking and the data of the interface checks are from the ENTSO-E Transparency Platform (\url{https://transparency.entsoe.eu}). The mFRR requests of DK1 and DK2 are from the Energi Data Service of Energinet (\url{https://www.energidataservice.dk}). The mFRR need, the direction, the activated mFRR and aFRR volumes and the net mFRR export of FI are from Fingrid Open Data (\url{https://data.fingrid.fi}), which requires a free registered key. The bidding zone borders of the Nordic capacity calculation region are from ACER Decision 10/2025, Annex~II \citep{acer2025decision10annexii}. Supplementary Section~\ref{S-sec:s_api} describes the interfaces and the data that they return.

\bibliographystyle{elsarticle-harv}
\bibliography{references}

\clearpage


\section*{Supplementary material}

# Supplementary material for

How deadbands reprice imbalance prices in Nordic balancing markets

## S1 Supplementary Materials and Methods

### S1.1 Price formation: outside Norway and Sweden, the imbalance price often differs from the mFRR price

The national price rules of Section 2 of the main text show in the data (Supplementary Figure S1). Over the window, the imbalance price equals the mFRR price of the direction in 88.7% of the directed zone-ISPs. In the Norwegian and Swedish zones the share is 100.0%, as their rule requires. In DK1, DK2 and FI the share stays below 100% in every month, because these zones also use the aFRR price, and the lowest share of a zone over the window is 48.4% in DK2. The Danish shares are already below 100% in March and April 2025, because Energinet applies the Finnish model from 19 March 2025 (Energinet, 2026a). The Finnish share falls from June 2026, when the volume-weighted price starts.

A rebuild of the Finnish price confirms the Finnish rule. Up to 31 May 2026 21:00 UTC, the higher or lower of the mFRR and aFRR prices from eSett equals the published FI price in 98.6% of 17,774 up ISPs and 97.4% of 25,593 down ISPs. After that time the rebuilt price matches in only 31.4% and 30.5% of the ISPs, because the volume-weighted price then applies. A rebuild of the volume-weighted price would need the activated aFRR and mFRR volumes behind Fingrid's registered key, and we have not made this rebuild. The rule matches every FI ISP only from 19 March 2025, and we could not identify the rule that set the FI price from 4 to 18 March 2025. We specified this check after the first descriptive results.

### S1.2 Finnish changes to the aFRR price in 2025

Finland is the treated zone of the floating deadband and a comparison zone of the pre-specified Danish test, so its own changes in 2025 matter. Fingrid connected Finland to the European aFRR platform PICASSO (ENTSO-E, 2026) on 26 March 2025 (Fingrid, 2025c), and it opened the Finnish and Estonian border for aFRR exchange on 7 May 2025 (Fingrid, 2025a).

From 6 May to 25 August 2025, the FI imbalance price carried a sign error (Fingrid, 2025b). The error lay in the avoided-activation value of the volume-weighted aFRR price. eSett corrected this error in its published data, and our raw files date from November 2026, so the clean FI table holds the corrected values. In the night of 16 June 2025, Fingrid activated all down-regulation bids in Finland during a surplus (Fingrid, 2025d). The Danish comparisons leave out the four hours from 15 June 2025 22:00 to 16 June 2025 02:00 UTC, in which this incident set the Finnish imbalance price to −10,000 EUR/MWh. We found no official source for a Danish, Norwegian or Swedish connection to PICASSO inside the window.

### S1.3 The split for a deadband

This subsection states formally the split for a deadband that Section 3.2 of the main text describes, and it derives it. The notation is that of the main text. $N_t$ is the net mFRR need of a zone in ISP $t$ before any rounding, $c$ is the size of the deadband, $R$ is the event $|N_t| \leq c$ and $L$ its complement. Assumption (i) is that the deadband does not change the distribution of $N_t$. $s_0$ and $s_1$ are the shares of ISPs in $R$ without a direction before and after

the change, and $q = \Pr(R)\,(s_1 - s_0)$ is the share of removed ISPs among all ISPs. In a directed ISP the spread is $g_k(N_t)$, with $k = 0$ before and $k = 1$ after the change, and $g_1^0$ is the spread that a removed ISP would have had after the change without the deadband.

**Proposition S1.** *Assume (i) and that the ISPs of $L$ and the ISPs of $R$ that had no direction before keep their status. The change $\Delta$ in the mean spread splits into a repricing effect $\Delta_{\text{rep}}$ and a residual change $\Delta_{\text{res}}$,*

$$
\begin{aligned}
\Delta &= \Delta_{\text{rep}} + \Delta_{\text{res}}, \qquad \Delta_{\text{rep}} = -q\,E[g_1^0 \mid R, \textit{removed}], \\
\Delta_{\text{res}} &= \Pr(L)\big(E[g_1 \mid L] - E[g_0 \mid L]\big) + \Pr(R)(1 - s_1)\big(E[g_1 \mid R, \textit{directed}] - E[g_0 \mid R, \textit{directed}]\big) \\
&\quad + q\,E[g_1^0 - g_0 \mid R, \textit{removed}].
\end{aligned}
$$

*Let $u_0$ be the share of all ISPs without a direction before the change, and let $\underline{m}$ and $\overline{m}$ be the means of the lowest and the highest share $q/(1 - u_0)$ of the distribution of $g_0$ among the ISPs with a direction before the change. If $E[g_1^0 \mid R, \textit{removed}] = E[g_0 \mid R, \textit{removed}]$, then $\Delta_{\text{rep}} = -q\,E[g_0 \mid R, \textit{removed}]$ and $-q\,\overline{m} \le \Delta_{\text{rep}} \le -q\,\underline{m}$, and both bounds are attained.*

**Corollary S1.** *If the need $N_t$ of each ISP before rounding is public, it identifies $R$, $s_0$, $s_1$ and $q$, and under (i), the stability of the kept set and either assumption on $g_1^0$ it identifies $\Delta_{\text{rep}}$ and $\Delta_{\text{res}}$. If the need is public only after rounding, it identifies $\Pr(R)$ and $s_0$ before the change, $s_1$ from the ISPs with a published need of zero after it, and through (i) $q$. When $s_1$ is close to 1, the removed ISPs are the directed ISPs of $R$ before the change, so $\Delta_{\text{rep}}$ and $\Delta_{\text{res}}$ are identified as above and $\Delta_{\text{res}}$ rests on the ISPs with $|N_t| > c$. Otherwise $\Delta_{\text{rep}}$ is only bounded within $R$. If only the directions and prices are public, they identify the change in the share of ISPs without direction and the distribution of $g_0$, but not $R$, and they bound $\Delta_{\text{rep}}$ as in Proposition S1.*

The derivation of Proposition S1 starts from the mean spread before and after the change. Each mean is a sum over $L$ and over the ISPs of $R$ that keep a direction, lose their direction or never had a direction. Adding and subtracting $q\,E[g_1^0 \mid R, \text{removed}]$ then gives the repricing effect and the residual change. Under the reference assumption $E[g_1^0 \mid R, \text{removed}] = E[g_0 \mid R, \text{removed}]$, the repricing effect uses the spreads of the removed ISPs before the change. It therefore equals the other order of Eq. (1) of the main text, the new rule applied to the state before the change.

Under the parallel assumption, the spreads in $R$ would have changed like those of the kept ISPs, so $\Delta_{\text{rep}} = -q\,(E[g_0 \mid R, \text{removed}] + E[g_1 - g_0 \mid L])$. This version moves the removed ISPs to the state after the change, as Eq. (1) of the main text moves them, so the two reported values also span the two orders of the split. The bounds are the trimming bounds of Lee (2009), which build on the bounds of Horowitz and Manski (1995) for contaminated data, with the trimming share $q/(1 - u_0)$. Here they apply to a change in time rather than to a treatment group. Where the TSO publishes the need only after rounding, the published need inside the band is zero after the change, so assumption (i) can then be checked only for $|N_t| > c$.

## S1.4 Data cleaning and checks

Fixed rules turn the raw eSett and ENTSO-E files into the clean tables of the paper. One clean table holds one bidding zone, which eSett calls a market balance area, on a time grid of 60 min before 2023-05-21 22:00 UTC and of 15 min from then on. The paper uses the rows from 2025-03-04 00:00 UTC to 2026-11-27 00:00 UTC, end exclusive. The window ends with the latest day that had a final eSett imbalance price at the time of retrieval.

### S1.4.1 Sources and their roles

The eSett imbalance price is the trusted price of every zone, because eSett settles the imbalances of the BRPs with it (eSett Oy, 2026, Section 2.3.1). The imbalance price that the TSOs report to ENTSO-E (A85) serves only as a cross-check, and the ENTSO-E imbalance volume (A86) is reported but not used. The day-ahead

price comes from ENTSO-E A44. Before 2025-09-30 22:00 UTC the day-ahead price is constant within each hour, so the four ISPs of one hour share one day-ahead price. The mFRR and aFRR prices and the dominating direction come from the same eSett records as the imbalance price, and an ISP without a direction has the value 0 in the direction field.

### S1.4.2 Cleaning rules

The clean step applies its rules in a fixed order and writes a quality-control record for each table. The record gives the rows in, the rows out and the rows removed for each named reason, and the step stops if these numbers do not add up. Raw files are never edited. When a later retrieval returns a changed file, the earlier file moves to a folder of superseded files. The clean step reads only the current file. eSett values from 00:00 UTC of the retrieval day onward are set to missing, because eSett may still revise them, while the raw files keep these values. An eSett row is dropped as a duplicate only when it equals another row in every field.

Three further rules protect the data. No clean table may hold two rows with the same timestamp, and the test finds 0 duplicate timestamps in 113 clean tables. An ISP with an imbalance price above 1000 EUR/MWh in absolute value is flagged as extreme, and its value is never changed or dropped. Two values count as different only when they differ by more than 0.01 EUR/MWh, because the sources round to the cent.

### S1.4.3 Checks

The audit compares each clean table with the expected time grid and with the second source. In the paper window, every zone has a final imbalance price in every ISP, and 0 zone-ISPs lack a day-ahead price. The day-ahead price that eSett implies matches ENTSO-E A44 in 729,216 zone-ISPs except 20 in NO4, with a largest difference of 2.43 EUR/MWh.

The eSett imbalance price matches ENTSO-E A85 in all but 5 of 726,593 compared zone-ISPs. The mismatches are 1 in DK1, with a largest difference of 2082.23 EUR/MWh, 2 in FI (35.99), 1 in NO3 (92.99) and 1 in NO4 (97.00). Almost all smaller differences are exactly 0.01 EUR/MWh, which is rounding. From 2025-04-01 22:00 to 2025-04-02 19:15 UTC, ENTSO-E A85 reports zero in 43 DK1 ISPs and 43 DK2 ISPs where eSett reports prices, and the audit treats these zeros as missing.

## S1.5 Design of the panel of rule changes

For each rule change of Table 3 of the main text, the panel compares the 28 days before the change with up to 84 days after it. A window is shorter where the next rule of the same zones begins soon after. Two windows follow special rules. The window of the Danish price model of March 2025 starts at the start of the EAM and ends at the Danish deadband. The window of the Norwegian deadband, which has a month but no day, leaves out May 2026 and starts at the Norwegian price-elastic demand. Most windows still contain other changes of Table 1 of the main text, which the run flags but does not remove.

The treated zones are the zones of the rule. The comparison group is NO for Danish and Swedish rules and SE for Finnish and Norwegian rules. Only ISPs in which every zone of both groups has a price, a day-ahead price and a direction enter the panel. For rules that may remove directions, the run computes the trimming bounds of Proposition S1 per treated zone from the change in its share of ISPs without direction, and then averages them over the zones whose share rises. For the two formula changes, the run applies the old and the new formula to the published mFRR and aFRR prices of each ISP, in both orders of Eq. (1) of the main text where the new formula can be rebuilt.

A value counts as established only if the old rule reproduces at least 90% of the published prices of directed ISPs before the change. Intervals come from a day bootstrap within each phase with 1,000 draws, with the same days for the treated and the comparison group. The Finnish values net of SE contain interference, because the Finnish direction follows activations in an area that often contains Swedish zones. We wrote the design down

before the run and amended it once after an independent review, whose read-only checks had already produced rough values for some events.

## S1.6 Pre-specified tests and the order of the analyses

Table S1 lists every test whose pass criterion we committed to the project's version control before its result was computed. The commits are internal and carry no third-party time stamp, so we call these tests pre-specified rather than pre-registered. For each test, the table gives the question, the pass criterion and the result as reported at the time, in the terms of the criterion files. An extreme is an ISP with an imbalance price above 1000 EUR/MWh in absolute value, and every interval is a 95% day-bootstrap interval unless the row says otherwise.

The analyses were specified one after another, and all of them except the hold-out test use the same clean tables of the 12 zones from 2025-03-04 onward. Each criterion was committed before its own result, but every later criterion was written after the results of the earlier tests were known. The pilots A (isolation) and B (generation mix) came first, in commit `2e6304b` on 2026-11-29. The within-zone wind pilot, the isolation share pilot and the outage pilot followed in commits `fe8e893`, `d0bdf72` and `f667420`, each after the result of the pilot before it.

The rule-change tests came next. Their first round was fixed in commit `6eb934f`, and the second round of the Danish deadband in `e19c5f7`. The third round of the Danish deadband, with Finland as a comparison and placebo dates after the start of the EAM, was fixed in `5c37a86`, and the second round of the Finnish changes in `cab6a42`. The fault-line sign test was fixed last, in commit `56f3145` on 2026-11-30. Its idea came after the pilots and the rule-change tests on the same data, so this test does not use fresh data. The hold-out fault-line test, fixed in commit `4938f5b` on 2026-12-05 before its result, applies the same hypothesis and criteria to the hourly two-price period from 2017-05-31 22:00 to 2021-10-31 23:00 UTC, which no earlier analysis used.

The split of the main text came after all tests. The third round of E1 fixed a share-based repricing effect of the Danish deadband, after the second round had passed, and the split with the Energinet need agrees with this value. The split, its bounds and the analyses of Section S1.13 are not pre-specified (Olken, 2015). The descriptive numbers of the main text, such as the counts of extremes and the shares of ISPs priced at mFRR, are not tests either. No analysis that was specified after its own result is presented as pre-specified.

The fault-line sign test fails both in the EAM data and in the hold-out period. In hours with a long dominating direction, a day-ahead premium goes with a lower signed difference between the imbalance and the day-ahead price, by $-2.81$ EUR/MWh $[-3.12, -2.49]$ in NO and SE and $-8.42$ EUR/MWh $[-9.33, -7.52]$ in DK and FI. This result contradicts the hypothesis. A failed test fits both a wrong hypothesis and data too thin to show a true effect, so the conclusions of the main text rest on the split and the interface checks, not on these failures.

## S1.7 Pilots

Five pilots looked for zone-level features that go with extreme prices in the EAM period. Each pilot had a pass criterion fixed before its result (Supplementary Table S1). The pilots, however, built on each other and used the same data, so we report them as pilots and not as confirmatory tests, and none of them supports a causal reading.

Pilot A asks whether an extreme price is more frequent when a zone is isolated, that is, when the zone has a direction and every neighbour across a border of the Nordic capacity calculation region has a different one. A Mantel-Haenszel risk ratio with zones as strata gives 1.87 [1.43, 2.42], below the required 2. The ratio exceeds one in 5 of the 9 zones with 10 or more extremes, fewer than the required two thirds, so pilot A fails. Pilot B asks whether the extreme rate of a zone goes with its generation mix in 2025, from ENTSO-E A75, with a Spearman correlation over the 12 zones and a permutation test. Zones with more hydro power have fewer extremes ($\rho = -0.92$, $p < 0.001$), while zones with more wind ($\rho = 0.82$, $p = 0.002$) and thermal power ($\rho = 0.94$, $p < 0.001$) have more extremes, while the nuclear share shows no association ($\rho = 0.26$, $p = 0.410$).

This pass rests on 12 zones in one cross-section, so it cannot separate the mix from the location of a zone in the grid.

The three later pilots fail. The wind pilot asks whether, within a zone and month, positive extremes are more frequent when the wind share is low and negative extremes when it is high. Its risk ratios are 1.14 [0.82, 1.57] for positive and 1.27 [0.43, 3.18] for negative extremes, in data that end on 2026-01-01. The wind pilot measures the wind share of each ISP, not the supply of flexible bids in a zone, so it does not test the reading of pilot B. The isolation share pilot replaces the binary isolation of pilot A with the share of neighbours in the opposite direction, within zone and day, in NO and SE. Its relative effect, the slope divided by the mean extreme rate, is 0.96 [0.40, 1.54], below the required 1, with a slope of 1.0 extremes per 1000 ISPs per unit of the share [0.4, 1.6].

The outage pilot compares extremes and the isolation share during forced outages of large generation units and transmission lines from ENTSO-E (A77, A80 and A78) with the same hours one week before and after, in NO and SE. Over 16,209 event hours, the extreme rate changes by −0.5 per 1000 ISPs (placebo percentile 21.9) and the isolation share by 1.0 percentage points (placebo percentile 58.1). Neither outcome rises above the placebo distribution. In DK and FI, which the criterion reports separately and leaves out of the decision, both outcomes exceed the placebo threshold, with placebo percentiles of 99.4 and 98.6. The criterion file of the pilot sets the size and duration of an outage event.

## S1.8 Sensitivity of the rule-change tests

The criterion files of the rule-change tests fixed several sensitivity analyses before their results. These analyses do not enter the pass decision, and they change no result in Supplementary Table S1. Spread estimates are differences-in-differences of the mean spread in EUR/MWh with 95% day-bootstrap intervals. First stages are differences-in-differences of the share of ISPs without a direction, in percentage points.

For the Danish deadband, the first check uses post windows of 56 and 112 days instead of 84 days. Against NO in the second round, the first stage is 14.4 [13.0, 15.7] and 14.6 [13.7, 15.5], against 14.4 in the main window. The spread estimate is −21.34 [−42.42, −1.68] and −27.31 [−45.87, −8.51], against −29.89 [−48.88, −11.07]. A post window that ends before the Swedish tolerance band of 2025-06-18 gives −36.87 [−61.32, −13.28] against NO.

In the third round, the spread estimate against FI is −16.62 [−40.86, 7.39] for 56 days and −24.85 [−46.38, −1.94] for 112 days, against −24.90 [−46.05, −0.84] for 84 days. Against NO, it is −21.41 [−41.84, −1.77] and −27.36 [−47.53, −8.66], against −29.95 [−49.33, −10.89]. For the comparison with FI, a 25-day pre window gives −28.88 [−53.61, −4.65], and keeping the Finnish incident of 2025-06-16 gives −34.26 [−66.32, −5.46].

The placebo dates differ between the rounds. In the second round they are Mondays at 10:00 UTC before the start of the EAM, and the spread estimate lies at placebo percentile 0.0. In the third round they are days at 10:00 UTC after the start of the EAM and before the deadband, with a 28-day post window, and the percentiles are 34.3 against FI and 5.7 against NO. The Danish change of price model and the Finnish connection to PICASSO fall inside most of these placebo windows.

For the Finnish floating deadband (E2), the spread estimate is −24.70 [−49.86, −3.62] for a 56-day window and −17.52 [−46.08, 3.20] for a window that starts when the band reached its full size, against −17.10 [−44.41, 4.00] in the main window. For the Finnish volume-weighted price (E3), it is −20.63 [−28.48, −13.15] for 56 days and −13.53 [−20.99, −5.99] for 112 days, against −17.27 [−25.01, −9.60].

## S1.9 Extreme prices

Extreme prices are rare (Supplementary Table S2 and Supplementary Figure S2). They occur in 1,146 of 729,216 zone-ISPs, 994 positive and 152 negative, and 82.6% of them fall in DK1, DK2, SE3, SE4 and FI. NO1, NO2 and NO5 have 2, 4 and 6 over the same window. The counts are of published eSett prices and carry no interval.

Extremes are most frequent from March to May 2025 and fall through the second half of 2025, while DK1 and DK2 keep extremes in nearly every month. This fall runs through periods with and without rule changes, so the figure does not tie it to one change. For the same reason, the pre-specified tests of whether the rule changes reduced extreme prices are not informative. E1 fails on extremes. E2 passes on extremes with only 12 treated extremes before the change, but it fails on the spread and its first stage. E3 has 2 extremes before the change, too few to test, and it fails on the spread (Supplementary Table S1).

## S1.10 Checks of the Danish split

The checks of this subsection were specified after all pre-specified tests. They apply the rules of Section 3.2 of the main text with the Energinet request as the need $N_t$, a deadband of 25 MW and NO as the comparison group, with day-bootstrap intervals within each window. The request gives the requested up and down volumes of each Danish zone and ISP from the Energi Data Service (Energinet, 2026b), and every Danish ISP of the panel has a request. For the Finnish deadband, the split reads Fingrid's estimate of the Finnish need (Open Data dataset 377) and uses $c = 50$ MW with SE and NO as comparison groups. Every FI ISP of this panel has a need value.

A first check tests the rule that a rounded need removes the direction, so that $s_0 = 0$ and $s_1 = 1$. For each UTC month from March 2025 to November 2026, we count the Danish ISPs in three groups, with a request of zero, above 0 and up to 25 MW, and above 25 MW. We then give the share without direction in each group. In March to May 2025, ISPs with a request above 0 had no direction in at most 1.2% of cases in any month. In the 17 months after June 2025, only 2 of 98,688 ISPs had a request above 0 and up to 25 MW, which is how the deadband appears in the published request. The rise of the share without direction from August 2026 therefore comes from more ISPs with a request of zero, not from a change of the mapping.

A second check concerns the composition of the kept ISPs. The mean spread of the kept ISPs falls in each band of the need, from 25 to 50, 50 to 100, 100 to 200 and above 200 MW. The fall of the kept-ISP spread therefore does not come from a change in their composition by need. Over all six window choices, the change of the kept-ISP spread net of NO has an interval that includes zero.

The placebo dates are the second day of each month from July 2025 to August 2026 at 10:00 UTC, with 28 days before and 84 days after each. The deadband is in force in both windows of every placebo date. The windows of the dates from January to March 2026 contain the change of the Danish direction rule on 4 March 2026, and the Norwegian windows of the dates from February 2026 contain the Norwegian rule changes of April and May 2026. The share of placebo dates, counting the deadband, at which the kept-ISP change net of NO is at least as large in absolute value as at the deadband is 0.400, and the interval excludes zero at 4 of 14 dates. With the pseudo band, the interval of the repricing effect excludes zero at 3 of 14 dates, where a few ISPs with a need of 25 to 50 MW lost their direction.

Computed from the change in the share without direction instead of $q$, the Danish repricing effect is −16.71 EUR/MWh, because in Denmark the two shares agree. In Finland the same computation gives 0.16 EUR/MWh [0.03, 0.33].

## S1.11 Finnish ISPs with a larger need

In the Finnish ISPs with a need above 50 MW, the spread change net of SE is −22.69 EUR/MWh [−53.27, −0.33], and net of NO it is −19.70 EUR/MWh [−58.02, 9.23]. These comparisons leave out the in-band ISPs that kept a direction, which make up nearly all of the 15.4% of FI ISPs with a small need during the band. The window of the band also contains the updated Nordic mFRR price algorithm of 25 November 2025, the end of manual price corrections on 8 December 2025 and the price corrections of January 2026. It also contains the updated optimisation of 22 January 2026, which applied in every zone (Table 1 of the main text). These changes enter the comparisons of the kept ISPs but not the repricing effect, which rests on directions. We specified these comparisons after the results, and the pre-specified spread test of E2 fails, so we do not read them as an effect of the band.

## S1.12 Mechanism tests of the direction rule

We wrote the criteria of four tests of the direction rule before any of their results and committed them to the project's version control, after the split of the main text was known. Each test has its own verdict, without a correction for several tests, and Supplementary Table S3 gives the results. Intervals come from a day bootstrap with 1,000 draws, as in the main text. The windows are those of the main text, and the need is the Energinet request for DK and Fingrid's estimate for FI.

Test T1 asks whether Finland loses its direction, and follows its own need, only when it is cut off from the rest of the uncongested area. It classes an FI ISP as coupled when the FI day-ahead price equals the price of SE1 or SE3, because the day-ahead price is fixed before the balancing market. T1a passes, but only by 0.5 percentage points, because during the band the share without direction among the ISPs with a small need is 0.5% when FI is split and 0.0% in the 113 coupled ISPs. T1b fails, because the share of directed ISPs whose direction has the sign of the own need is not significantly higher when FI is split, with differences of −7.0 percentage points [−19.5, 12.4] before and 1.2 [−7.9, 10.2] during the band. Day-ahead coupling does not show whether capacity for balancing remains after intraday trading, so this class is a noisy measure of isolation and biases T1 towards zero.

The criteria keep a secondary classification by mFRR price sharing without a verdict, because T1a is close to mechanical under it and price sharing and direction come from the same activation optimisation. Under this classification T1b points in the predicted direction, with differences of 22.2 percentage points [15.9, 28.1] before and 23.4 [19.2, 27.9] during the band. We read T1 as failed, because its verdict rests on day-ahead coupling as the criteria fixed before any result.

Test T2 swaps the two direction rules on the observed prices. Under a Danish-style rule, in which a Finnish ISP takes the sign of its own need above the band and no direction inside it, the Finnish repricing effect at $c = 50$ MW would be −7.20 EUR/MWh instead of 0.03. Under a Finnish-style rule, in which a Danish ISP without direction takes the direction of a Nordic zone that shares its mFRR price, the Danish repricing effect would be −4.47 EUR/MWh instead of −16.66. Both predictions hold, so T2 passes in both countries.

The Finnish half follows from the definitions, because the Danish-style rule removes the direction of every Finnish ISP in the band, while the Danish half depends on how often the removed Danish ISPs shared their price with a zone that had a direction. Under either swapped rule some ISPs outside the band would also change direction, and T2 does not compute their prices. T2 uses the prices that the actual rule produced, so it shows what the direction rule alone does to the share of removed ISPs, not what the market would have done under the other rule. The Danish value of T2 differs slightly from the main text in its interval, because the run draws its own bootstrap samples.

Test T3 splits the Danish direction rule of 4 March 2026 with the published satisfied demand. The eSett direction followed the old rule in all Danish zone-ISPs before the change and the satisfied demand in all zone-ISPs after it, to four decimals. The Danish price formula reproduced the published price in more than the 90% of directed zone-ISPs that the criteria require, so all three gates hold. The rule left the direction unchanged in 99.8% of zone-ISPs, and its repricing effect is −0.06 EUR/MWh [−0.14, 0.01]. The part of the removed ISPs, −0.05 EUR/MWh, lies inside the public-data bounds of Table 3 of the main text, so T3 is consistent with the panel.

Test T4 asks whether the removed Danish ISPs had large former spreads because their zone shared its mFRR price with other Nordic zones. Before the deadband, removed ISPs that shared the price had a mean spread of 135.80 EUR/MWh, against 100.21 EUR/MWh for those that did not. The interval of the difference includes zero, so T4 fails, and price sharing remains a possible but not an established reason for the large spreads of the removed ISPs.

### S1.13 Robustness of the Danish spread comparison

The analyses of this subsection were specified after all pre-specified tests. They use the panel of E1, with the 28 days before and the 84 days after 2 June 2025 10:00 UTC, and they leave out the FI ISPs of the night of 16 June 2025. Each interval comes from a bootstrap over days within each window, as E1 fixed.

Supplementary Table S4 gives the difference-in-differences estimate of the Danish change for several summaries of the spread. Every summary includes the repricing effect, because the removed ISPs enter the post window with a spread of zero. The log and the capped spread reduce the weight of extreme prices, and the estimates keep their sign. A pre window that ends at the announcement on 21 May 2025 tests whether market parties reacted before the start, and the estimate against FI then includes zero. The placebo in time uses the same calendar window one year later. FI started its volume-weighted price on 1 June 2026, inside that window, and Statnett dates its deadband only to May 2026, so neither comparison is known to be free of a rule change.

A synthetic control (Abadie et al., 2010) builds the Danish mean daily spread from the ten other zones, with non-negative weights that sum to one and are fitted on the pre window. The Danish spread lies above every donor, so the fit in levels is poor, and we also fit series centred on their pre-window means. The centred fit gives a change of −35.74 EUR/MWh, with a root mean squared gap of 39.13 EUR/MWh in the pre window. A placebo in space, with each donor in turn as the treated zone, gives a permutation $p$ of 0.455 for the centred fit and 0.727 in levels. The donors share mFRR prices with DK in part, so they may themselves respond to the deadband, and the synthetic control does not separate the Danish change from the changes of the donors.

### S1.14 Bounds on the repricing effect of the Norwegian deadband

A Norwegian-language analysis by Statnett of June 2026 reports a deadband on the Norwegian mFRR demand from May 2026, without a day or a size (Statnett, 2026a). We set the change to 1 May 2026 00:00 UTC, pool the five Norwegian zones and use the 28 days before and the 84 days after it. No mFRR need is published for the Norwegian zones, so Corollary S1 gives only bounds.

The share of Norwegian ISPs without direction rises from 0.1% [0.1%, 0.2%] to 1.1% [0.8%, 1.4%]. If the removed ISPs had the largest spreads, the repricing effect is −1.93 EUR/MWh [−3.22, −1.08], and if they had the smallest, the repricing effect is 0.00 EUR/MWh. The mean Norwegian spread changes by −2.36 EUR/MWh [−4.92, 0.36]. The bounds are narrow because the share without direction rises by about one percentage point, much less than in Denmark. A date error of up to a month would move both windows, and the price-elastic mFRR demand of 16 April 2026 falls inside the pre window (Statnett, 2026b).

### S1.15 Formula changes in the panel

For two formula changes, the old rule can be applied to published prices, but neither value is established. For the Danish price model of 19 March 2025, the old rule is the mFRR price of the direction. This rule reproduces 85.9% of the published prices of directed ISPs in the two weeks before the change, below the 90% that the design requires. Applied to the ISPs after the change, the old rule gives spreads that are lower than the published ones by 54.16 EUR/MWh [49.22, 59.30]. The new rule applied to the ISPs before the change gives 9.13 to 23.26 EUR/MWh, against a measured change of 1.34 EUR/MWh [−28.07, 28.35]. The pre window of this change covers the first two weeks of the EAM, and the share without direction also fell in this event.

For the Finnish volume-weighted price, the two readings of the old down price give −7.11 and 0.19 EUR/MWh, against a measured change of −20.91 EUR/MWh. The Danish values show that a before-and-after change near zero may hide a formula effect. Neither value, however, establishes the size or the sign of such an effect.

### S1.16 Further limits

Section 4.8 of the main text gives the main limits, and four further limits concern the data. First, the results do not show whether the deadband improved or worsened the balancing of the system, which would need the activated volumes and the costs of the TSOs. Second, outside Finland no public series gives the activated mFRR and aFRR volumes per zone and border, so no result here says which zone’s need set a price. Third, the Finnish need series does not show the size of the floating band in each ISP, so the Finnish result rests on bands of 10, 25 and 50 MW. Finally, the interface checks of the central platform cover single days, and for the Norwegian and Swedish portals we report what we did not find, not that the data do not exist (Section S1.17).

### S1.17 Interfaces and data access

We requested from the public interfaces the data that an outside evaluator would need to separate the repricing effect from the market response (Section 5 of the main text). All checks used single days or a sample of days, and we store the responses with the raw data. Activated mFRR volumes (ENTSO-E A24, scheduled and direct activation) return data for FI in 20 of 20 requests on 10 sample days. In earlier checks they also returned data for the other zones, where they equalled the activations that Statnett reports for NO and the local activations that Energinet reports for DK. A24 is therefore the volume activated inside a zone, not the TSO’s need and not the exchange on each border. For aFRR, the A24 values for FI look like offered rather than activated volume, which we have not verified.

Individual balancing energy bids (ENTSO-E A37) return data for FI only, and requests for the Norwegian, Swedish and Danish zones and control areas return no data. Older FI bids come from the archive store, which returned bids on 6 of 6 sampled days, with 34,557 to 62,964 bids per day. Even with these bids and the A24 volume, a simple FI merit order gives the exact published FI mFRR price in only 33.8% of 829 ISP-directions. The published price, however, lies between the last activated FI bid and the next one in 96.3% of them. The price is often set by a bid in another zone or by bid properties that the check did not model.

On the day that we checked, the central platform returned no cross-border balancing data for the Nordic borders. Cross-zonal capacity for balancing (A31 with the balancing business type) and netted and exchanged balancing volumes (A30) return data in 0 of 120 requests on 40 directed Nordic borders on 2026-01-15. On the same day, physical flows (A11) return data on 40 of the 40 borders, and the intraday capacity (A31 for the intraday auctions) on 38. Neither series gives the capacity left for balancing after intraday trading. Requests with the control-area codes of the four Nordic countries return balancing data in 0 of 30 requests on 10 directed borders, while physical flows return data on 10 of them, so the interface accepts these codes.

As a positive control, we sent the same requests for the same day on three Continental borders, those of Germany and Luxembourg with Austria and with the Netherlands, and the border between the Netherlands and Belgium. They return data in 6 of 18 balancing requests, all of them on the border between the Netherlands and Belgium in both directions. The empty answers for the Nordic borders therefore reflect what is published, not the form of the requests. Fingrid Open Data publishes the FI need, direction, activated mFRR and aFRR volumes and the net mFRR export through an interface that needs a free registered key, and Section 4.3 of the main text uses these series in Table 2.

## S2 Supplementary Figures

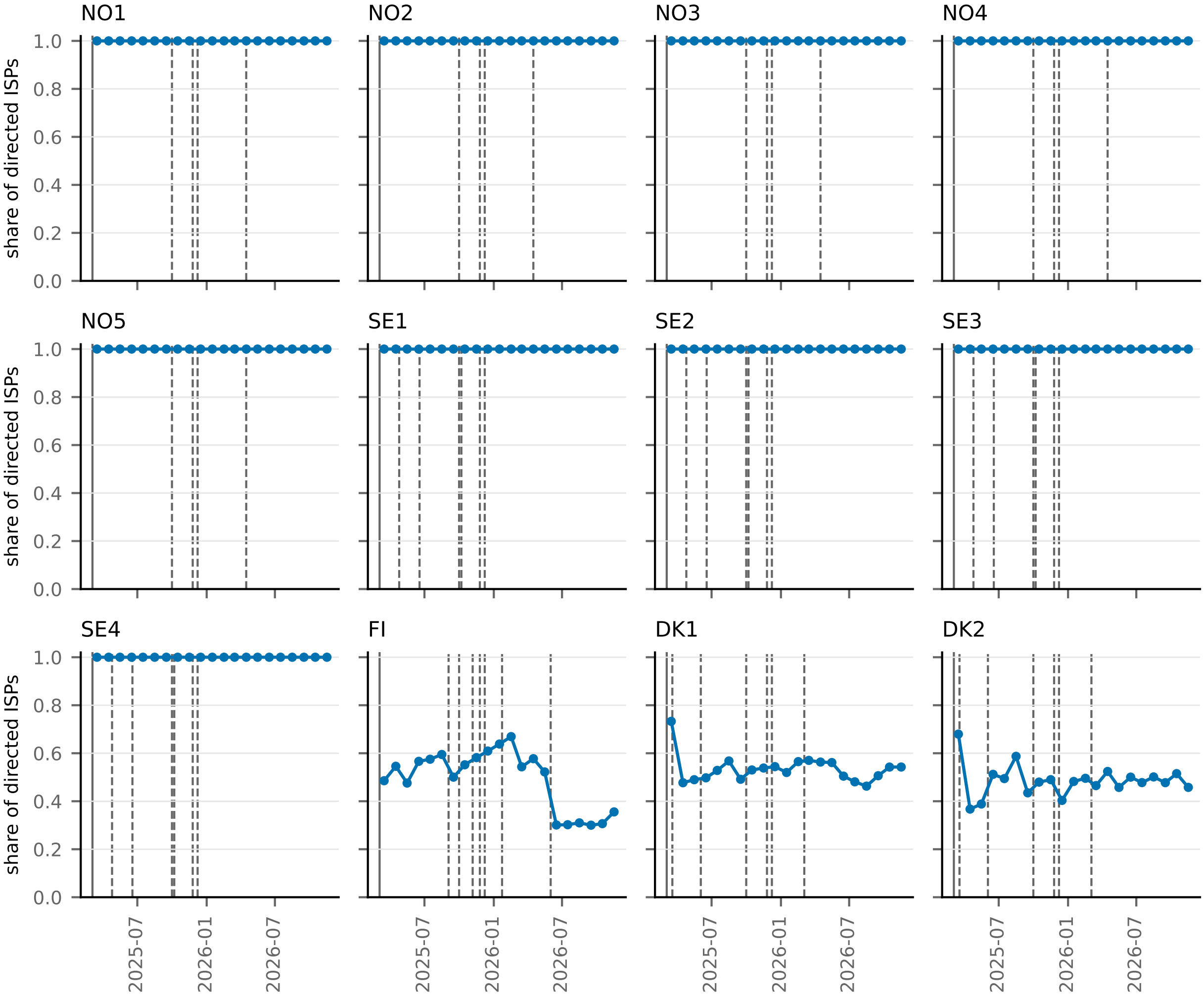


Figure S1: Monthly share of directed ISPs in which the imbalance price equals the mFRR price of the dominating direction, per bidding zone, 4 March 2025 to 27 November 2026 (UTC, by calendar month). The solid line marks the start of the mFRR EAM. Dashed lines mark the dated rule changes of Table 1 of the main text that change a price rule or the direction, in the zones they concern.

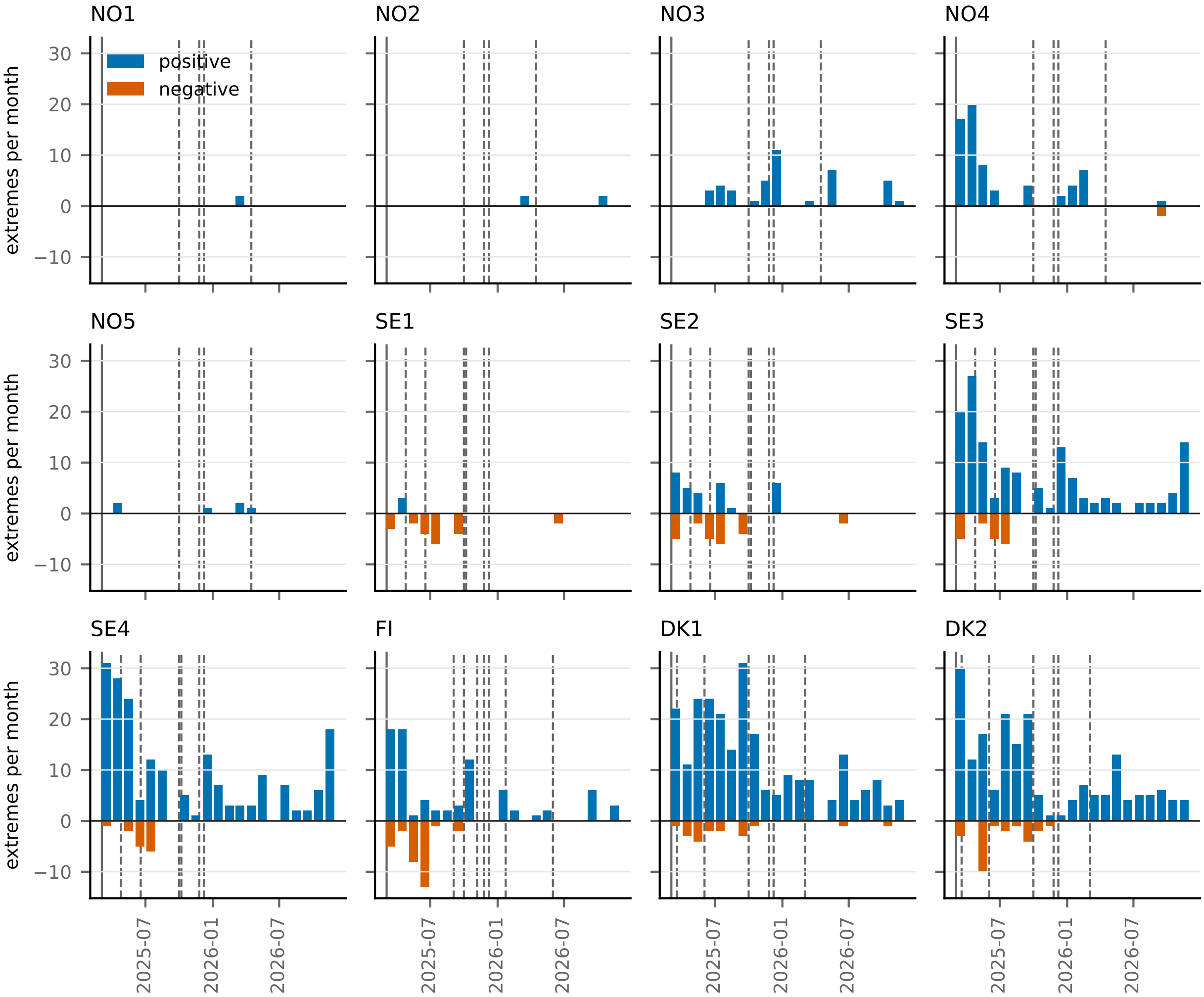


Figure S2: Monthly count of extreme imbalance prices per bidding zone, 4 March 2025 to 27 November 2026 (UTC, end exclusive), by UTC calendar month. Positive extremes (imbalance price above 1000 EUR/MWh) are drawn upward in blue, and negative extremes (below −1000 EUR/MWh) downward in vermillion. The solid and dashed lines are as in Supplementary Figure S1. The first and the last month are incomplete.

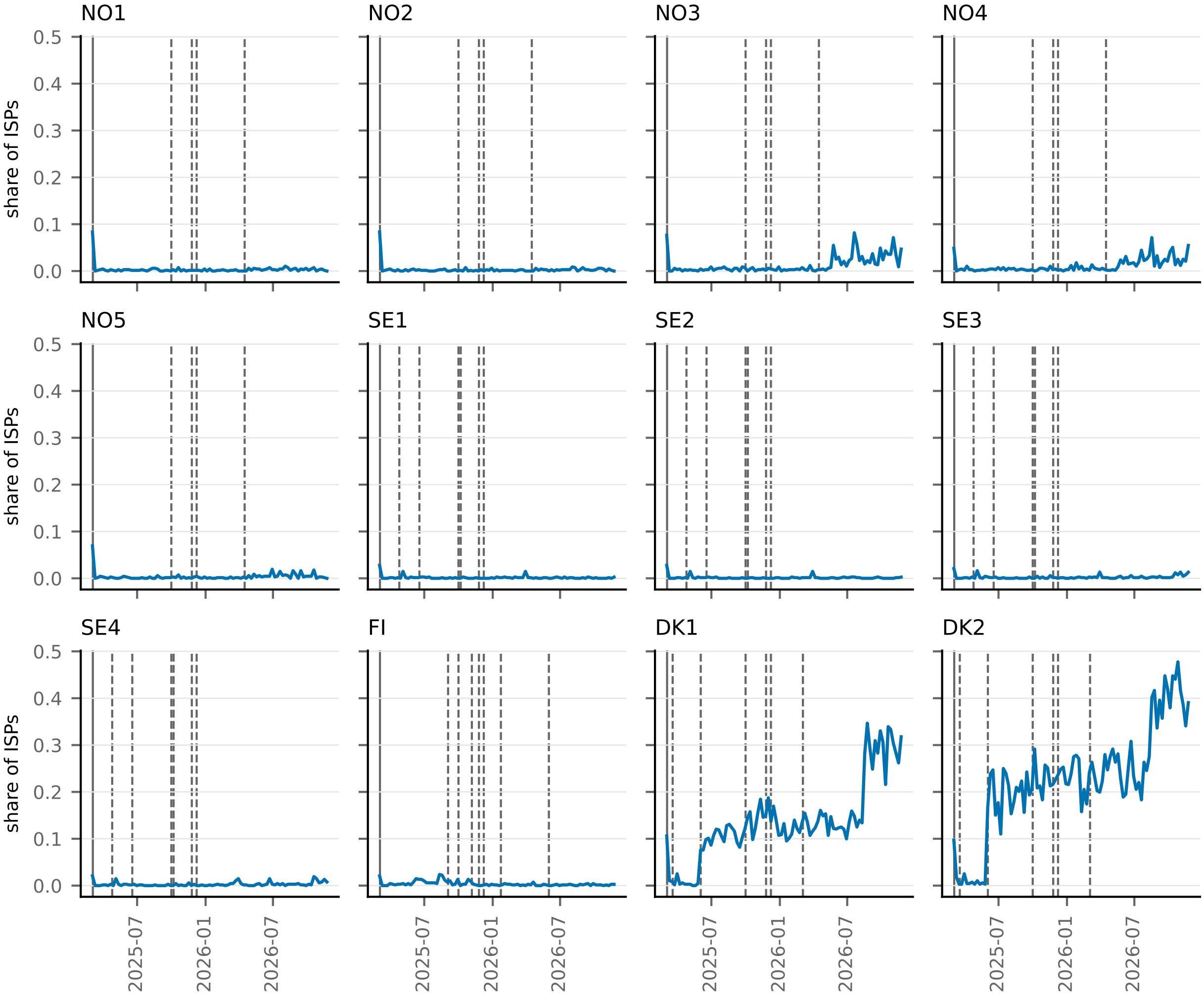


Figure S3: Weekly share of ISPs without a dominating direction per bidding zone, 4 March 2025 to 27 November 2026 (UTC, end exclusive). Weeks start on Monday 00:00 UTC. The solid and dashed lines are as in Supplementary Figure S1. Figure 2A of the main text pools DK1 and DK2 and the Norwegian and Swedish zones.

# S3 Supplementary Tables

**Table S1.** Pre-specified tests, with the pass criterion fixed before each result and the result as reported.

| Test | Question | Pass criterion | Result |
| --- | --- | --- | --- |
| Pilot A | Is an extreme price more frequent when a zone's dominating direction differs from every neighbour's (isolated)? | Mantel-Haenszel risk ratio (zone strata) at least 2 with lower bound above 1. Zone-day ratio above 1. Ratio above 1 in two thirds of zones with 10 or more extremes | FAIL: risk ratio 1.87 (1.43 to 2.42). 5 of 9 zones above 1 |
| Pilot B | Is a zone's extreme rate associated with its 2025 generation mix? | Spearman correlation over 12 zones between the extreme rate and each of four generation shares. Pass if one share has —rho— at least 0.6 and permutation p below 0.0125 | PASS: hydro −0.92, wind 0.82, thermal 0.94. Nuclear 0.26 (12 zones, cross-section) |
| Wind share (C) | Within a zone, are extremes more frequent when the wind share is unusually low (positive) or high (negative)? | Risk ratio (zone x month strata) at least 2 with lower bound above 1, and above 1 in two thirds of zones. C1 or C2 | FAIL: C1 ratio 1.14 (0.82 to 1.57). C2 ratio 1.27 (0.43 to 3.18) |
| Isolation share | Within zone and day, are extremes more frequent when more neighbours have the opposite direction (NO and SE)? | beta above 0 with lower bound above 0. Relative effect at least 1. Beta above 0 in two thirds of zones | FAIL: slope 1.0 per 1000 ISPs (0.4 to 1.6). Relative effect 0.96 |
| Forced outages | Do extremes and the isolation share rise during forced outages, against the same slots one week before and after (NO and SE)? | At least 1,000 event hours. Pooled change above 0 and above the 97.5th placebo percentile, for one outcome | FAIL: extremes −0.5 per 1000 ISPs (placebo percentile 21.9). Isolation share 1.0 percentage points (placebo percentile 58.1) |
| Rule changes E1 to E3 | Are rule changes followed by fewer extremes than in comparison zones (difference-in-differences)? | Testable with 10 or more treated pre extremes. Beta below 0 with 98.33% upper bound below 0. Drop of a quarter. Pre-trend interval contains 0 | E1 DK deadband FAIL. E2 FI floating deadband PASS (12 treated pre extremes). E3 FI volume-weighted price not testable (2) |
| E1 round 2 | DK deadband against NO1 to NO5: first stage (no-direction share), main (spread), secondary (extremes) | First stage lower bound above 0. Spread beta below 0 with upper bound below 0, placebo percentile below 5, pre-trend contains 0 | First stage PASS 14.4 percentage points. Spread PASS −29.89 (−48.88 to −11.07) EUR/MWh. Extremes FAIL |
| E1 round 3 | DK deadband against FI and NO separately, with weekly event study and post-EAM placebo dates | Spread must pass against both groups: upper bound below 0, placebo percentile below 5, pre weeks contain 0 | First stage PASS. Spread FAIL (placebo percentile 34.3 for FI and 5.7 for NO. NO pre week −3 interval excludes 0) |
| E2 | FI floating deadband against NO and SE | First stage lower bound above 0. Spread beta below 0 with upper bound below 0, placebo percentile below 5, pre-trend contains 0 | FAIL: first stage −0.3 percentage points. Spread −17.10 (−44.41 to 4.00) EUR/MWh. Pre-trend fails |
| E3 | FI volume-weighted imbalance price against SE | As E2, with first stage = share of ISPs where imb_price differs from mFRR | First stage PASS 23.5 percentage points. Spread FAIL (placebo percentile 18.2). Extremes FAIL |

| Test | Question | Pass criterion | Result |
| --- | --- | --- | --- |
| Fault-line sign | Within zone and day, does a day-ahead premium (discount) with a short (long) balancing direction go with more positive (negative) extremes? | P1, P2 lower bound above 0. Falsification P3a, P3b, C3a, C3b must hold | NOT SUPPORTED: P1, P2 fail. C3b fails in NO+SE and DK+FI. C3a fails in NO+SE |
| Hold-out fault-line sign | Does the fault-line sign pattern appear in the two-price period from 2017-06 to 2021-10, which no earlier test used? | As the fault-line sign test, with the consumption imbalance price of each hour. Signed-spread tests C1 to C3b decide where extremes are too few | NOT SUPPORTED: extremes not testable. C2 and C3b fail in NO+SE (C3b −2.81) and DK+FI (C3b −8.42). C3a fails in NO+SE |

Table S2: Extreme imbalance prices per bidding zone, 4 March 2025 to 27 November 2026 (UTC, end exclusive). An extreme price is a zone-ISP with an imbalance price above 1000 EUR/MWh in absolute value. Every zone has the same number of ISPs in the window, with a final price in each.

| | DK1 | DK2 | SE4 | SE3 | FI | NO4 | SE2 | NO3 | SE1 | NO5 | NO2 | NO1 |
|---|---|---|---|---|---|---|---|---|---|---|---|---|
| Extreme ISPs | 260 | 215 | 202 | 159 | 111 | 68 | 54 | 41 | 24 | 6 | 4 | 2 |

Table S3: Mechanism tests of the direction rule. Estimates with 95% day-bootstrap intervals. Criteria written before the results (Supplementary Section S1.12).

| Test and quantity | Estimate | Verdict |
|---|---|---|
| T1a, FI band, ISPs with $0 < \lvert N_t \rvert \leq 50$ MW, share without direction, split minus coupled (percentage points) | 0.5 [0.1, 0.9] | pass |
| T1b, directed FI ISPs, share with the sign of $N_t$, split minus coupled, pre window (percentage points) | −7.0 [−19.5, 12.4] | fail |
| T1b, the same in the band window (percentage points) | 1.2 [−7.9, 10.2] | fail |
| T2a, FI repricing effect under a Danish-style rule, $c = 50$ MW (EUR/MWh) | −7.20 [−9.60, −5.08], actual 0.03 [−0.02, 0.11] | pass |
| T2b, DK repricing effect under a Finnish-style rule (EUR/MWh) | −4.47 [−5.67, −3.49], actual −16.66 [−21.04, −13.31] | pass |
| T3, DK direction rule of 4 March 2026, repricing effect (EUR/MWh) | −0.06 [−0.14, 0.01], removed part −0.05 | consistent |
| T4, removed DK ISPs, mean spread shared minus not shared (EUR/MWh) | 35.59 [−0.62, 83.98] | fail |

Table S4: Difference-in-differences estimates of the change in the Danish spread around the deadband of 2 June 2025, DK minus the comparison group, in EUR/MWh (log spread in log points). Intervals are 95% day-bootstrap intervals. The first row is the pre-specified test E1, and the other rows are not pre-specified.

| Outcome | against NO | against FI |
|---|---|---|
| Mean spread, E1 round 2 and round 3 | −29.89 [−48.88, −11.07] | −24.90 [−46.05, −0.84] |
| Mean of $\log(1 + \text{spread})$ | −0.32 [−0.50, −0.13] | |
| Median spread | −14.38 [−21.99, −6.51] | −11.02 [−21.67, 0.12] |
| Mean spread capped at 1000 | −25.87 [−38.40, −13.91] | |
| Pre window ends at the announcement | −28.32 [−46.98, −9.80] | −9.54 [−36.30, 15.79] |
| Placebo in time, 2 June 2026 | 16.58 [−0.42, 30.94] | 30.42 [15.39, 43.28] |


\end{document}